\documentclass[%
 preprint,
 superscriptaddress,
 amsmath,amssymb,
 aip,jcp,
 floatfix,
 nofootinbib,
]{revtex4-2}

\usepackage[utf8]{inputenc}
\usepackage[T1]{fontenc}
\usepackage{graphicx}
\usepackage{bm}
\input{macros}
\makeatletter
\let\hzy@abstract@produce\frontmatter@abstract@produce
\let\frontmatter@abstract@produce\relax%
\newcommand{\printabstract}{\clearpage\section*{Abstract}\hzy@abstract@produce\clearpage}%
\makeatother

\begin{document}

\title{Hyperuniformity Disrupts Collective Softness and Delays Yielding in Disordered Solids}

\author{Zhiyuan Huang}
\affiliation{International Center for Quantum Materials, School of Physics,\\ Peking University, Beijing 100871, China}

\author{Chonhei Lo}
\affiliation{International Center for Quantum Materials, School of Physics,\\ Peking University, Beijing 100871, China}

\author{Erdal C. Oğuz}
\email[E-mail: ]{ecoguz@iphy.ac.cn (E.C.O.)}
\affiliation{Key Laboratory of Soft Matter Physics, Institute of Physics,\\ Chinese Academy of Sciences, Beijing 100190, China}

\author{Limei Xu}
\email[E-mail: ]{limei.xu@pku.edu.cn (L.X.)}
\affiliation{International Center for Quantum Materials, School of Physics,\\ Peking University, Beijing 100871, China}
\affiliation{Interdisciplinary Institute of Light-Element Quantum Materials\\ and Research Center, Peking University, \mbox{Beijing 100871, China}}
\affiliation{Collaborative Innovation Center of Quantum Matter,\\ Beijing 100871, China}
\affiliation{Sino-Russian Association of Fundamental Sciences, Physics Center,\\ Beijing 100871, China}%

\begin{abstract}
Disordered solids yield when localized plastic rearrangements organize into collective irreversible flow, yet how this transition can be continuously controlled without crystallization remains unclear. Here we show that, in a two-dimensional athermal glass with truncated long-ranged repulsion, interaction range provides a continuous, model-specific control parameter for structure and yielding. Increasing the interaction range progressively suppresses long-wavelength density fluctuations while preserving amorphous order and promoting an increasingly affine response. As these fluctuations become more suppressed, the undeformed soft landscape becomes less connected, and this reduced connectivity correlates with a larger yield strain. Under loading, local plasticity persists, but collective participation in large stress-drop events is reduced. Instantaneous low-frequency modes reveal a concurrent topological reorganization: negative topological defects preferentially localize near subsequent plastic-event cores during early loading, whereas this charge-selective association weakens toward yielding and plastic flow as defect structures become increasingly extended. Together, these results support a picture in which delayed yielding arises not from eliminating local softness, but from fragmenting its spatial organization and thereby suppressing collective failure pathways. The spatial connectivity of softness thus links long-wavelength structure to macroscopic yielding, suggesting a route toward crystal-like mechanical stability without crystallization or geometric optimization.
\end{abstract}

\maketitle
\printabstract

\section{Introduction}

The mechanical response of an amorphous solid differs fundamentally from that of an ideal crystal. Whereas a small imposed strain in the latter is accommodated predominantly by affine particle displacements, structural disorder generates additional nonaffine relaxation in the former~\cite{Maloney2006,Tanguy2002,Zaccone2011}. This relaxation reduces the elastic modulus and produces spatially heterogeneous displacement fields~\cite{Tanguy2002,Leonforte2006}. Such heterogeneities are encoded in the low-frequency vibrational landscape, identify regions susceptible to irreversible rearrangement, and can organize under continued loading into avalanches or shear bands associated with macroscopic yielding~\cite{Maloney2006,Widmer-Cooper2008,Manning2011,Ozawa2018,Shang2020}. A central question is therefore what determines whether local softness remains spatially isolated or becomes connected into collective nonaffine rearrangements that culminate in macroscopic failure.

Conventional structural descriptors based on short-range packing, such as local density or free volume, are markedly less predictive of plastic rearrangements than indicators that access longer-ranged elastic correlations, particularly those derived from low-frequency vibrational modes~\cite{Richard2020,Miao2025}. More generally, particle-scale two-body correlations may fail to reveal the structural organization governing the dynamics of disordered systems~\cite{Tanaka2019}. Long-wavelength density fluctuations provide a complementary structural perspective by probing correlations far beyond the particle scale. A configuration is hyperuniform when these fluctuations are anomalously suppressed: its static structure factor \(S(k) = N^{-1}\langle|\sum_{j=1}^{N} \exp(-i\mathbf{k}\cdot\mathbf{r}_{j})|^{2}\rangle\), where \(\mathbf{r}_{j}\) are the positions of the \(N\) particles and \(k = |\mathbf{k}|\) is the wave number, satisfies \(S(k) \rightarrow 0\) as \(k \rightarrow 0\), equivalently yielding particle-number fluctuations that grow more slowly with observation-window volume than in ordinary disordered systems~\cite{Torquato2003,Torquato2016,Torquato2018}. Crystals and quasicrystals are the canonical examples of hyperuniform systems with long-range structural order~\cite{Oguz2017,Oguz2019}. Hyperuniformity can also emerge in disordered systems lacking long-range positional or orientational order, revealing that large-scale uniformity does not require crystalline or quasiperiodic organization.

This coexistence of large-scale uniformity and local disorder occurs across systems with widely different microscopic physics, including confined and driven fluids, jammed packings, and amorphous materials~\cite{Torquato2016,Chen2023,Leoni2025,Lei2019,Tjhung2015,Weijs2015,Wilken2020,Ricouvier2017,Martelli2017}. The mechanical consequences of such large-scale uniformity in disordered solids, however, remain much less understood. Recent studies have shown that specially designed or optimized hyperuniform solids can display strikingly crystal-like mechanical behavior. Over-jammed hyperuniform packings develop a gapped vibrational spectrum and remain reversible to unusually large strains~\cite{Wang2025a}, while sterically optimized ideal non-crystals suppress low-frequency excess modes and respond almost affinely despite lacking crystalline order~\cite{Fan2026}. Optimized and stealthy hyperuniform structures also exhibit unusual wave, transport, and mechanical properties~\cite{Bolton-Lum2026,Casiulis2025,Torquato2015,Torquato2022,Klatt2022}. Beyond structural design, the yield point can also be tuned dynamically, for example by doping amorphous solids with active particles~\cite{priya2026tunable}.

These results raise a broader question: can comparable mechanical stabilization emerge spontaneously from ordinary physical interactions, without geometric optimization or an imposed target structure, and if so, what microscopic organization connects suppressed long-wavelength fluctuations to resistance against yielding?

The low-frequency vibrational landscape provides a natural candidate for this connection. Because nonaffine motion is governed by the inverse Hessian, low-frequency modes contribute disproportionately to nonaffine relaxation and to the reduction of the shear modulus from its affine Born value~\cite{Maloney2006,Lemaitre2006,Lerner2021}. Particles with large amplitudes in these modes form soft regions that correlate strongly with subsequent rearrangements in both model and experimental glasses~\cite{Widmer-Cooper2008,Manning2011,Richard2020,Miao2025,Tong2014}. Yet the existence of local softness alone cannot determine whether plasticity remains localized or develops into collective failure. What may matter instead is how softness is organized in space---whether susceptible regions form connected structures capable of supporting collective nonaffine rearrangements. This suggests that the spatial connectivity of softness, more than the amount of softness, may provide a microscopic link between long-wavelength structural organization and macroscopic yielding. In this picture, suppressing long-wavelength density fluctuations enhances mechanical stability not by removing local soft regions, but by fragmenting their spatial organization and thereby inhibiting the formation of collective failure pathways.

Low-frequency modes also admit a complementary topological description. In two dimensions, singularities in the eigenvector-orientation field define topological defects, with negative defects associated with saddle-like, quadrupolar soft structures and plastic rearrangement cores~\cite{Wu2023,Desmarchelier2024}. Related topological structures have been identified in nonaffine displacement fields and three-dimensional glasses~\cite{Baggioli2021,Bera2025a,Wang2025b,Bera2025b,wu2025geometry}. These observations suggest that topology can encode the organization of incipient mechanical instability. How this topological organization evolves as localized rearrangements give way to collective yielding, however, remains largely unexplored.

A physical route for testing these ideas is provided by low-density solids with long-ranged repulsion, closely related to Wigner glasses~\cite{Cho2020,Reichhardt2004,Ivlev2012}. For power-law interactions, collective screening suppresses long-wavelength density fluctuations, whereas truncation limits this screening~\cite{Blum1982,Martin1988,Campa2009,Bouchet2010,Lewin2022,Diamant2025}. Truncated long-ranged repulsion is also physically realizable: colloids that interact through a diffusing chemical field, such as light-driven porous microparticles~\cite{Feldmann2020} and catalytic colloids~\cite{Grosberg2020}, can repel each other through effectively \(1/r\) interactions whose range is limited, for example, by the finite penetration depth of the field~\cite{Grosberg2020}. Varying the interaction range therefore provides a continuous physical control over long-wavelength structure without directly optimizing particle positions or imposing a target configuration. This makes it possible to ask whether progressive suppression of long-wavelength fluctuations is accompanied by a reorganization of the low-frequency soft landscape, and how that reorganization is reflected in nonaffine response, plastic collectivity, and ultimately yielding.

Here we investigate a family of two-dimensional athermal Wigner glasses in which the interaction range is varied while number density, interaction exponent, composition, and preparation protocol are held fixed. Extending the interaction range progressively suppresses long-wavelength density fluctuations without inducing crystalline order and more than doubles the yield strain, while leaving the scaled pre-yield constitutive response nearly invariant. The enhanced stability is accompanied by fragmentation of the undeformed low-frequency soft landscape: the connectivity of soft regions decreases systematically as long-wavelength density fluctuations are suppressed and, remarkably, organizes the eventual yield strain. Consistently, the linear response becomes increasingly affine. Under loading, local plasticity persists, but large, spatially collective rearrangements are suppressed. Event-resolved topology reveals a concurrent reorganization from charge-selective localization of negative defects near incipient plastic events toward more extended defect structures as collective flow develops. Together, these results show that delayed yielding arises not from eliminating local softness, but from fragmenting its spatial organization and suppressing collective failure pathways. Soft-region connectivity thus emerges as a microscopic link between suppressed long-wavelength density fluctuations and macroscopic yielding.

The remainder of this paper is organized as follows. In Sec.~\ref{sec:methods}, we describe the model, the sample preparation, and the shear protocol; the analysis methods are detailed in the Supplementary Material. In Sec.~\ref{sec:results}, we present the results: we first show that increasing the interaction range suppresses long-wavelength density fluctuations and delays yielding (Sec.~\ref{sec:res-yield}), then relate the delayed yielding to fragmentation of the soft landscape (Sec.~\ref{sec:res-soft}) and to reduced collective participation in major plastic events (Sec.~\ref{sec:res-plastic}), and finally follow the topological reorganization that accompanies the progression from local plasticity to collective yielding (Sec.~\ref{sec:res-topo}). In Sec.~\ref{sec:discussion}, we discuss the implications of these findings and conclude.

\section{Model and Methods}\label{sec:methods}%

We study a two-dimensional inverse-power-law (IPL) system of \(N = 4000\) point particles of unit mass in a square periodic box of side \(L = \sqrt{N/\rho}\). The number density is \(\rho = 0.002\), giving a mean spacing \(a_{0} = \rho^{- 1/2} \simeq 22.36\). The total potential energy is \(\Phi = \sum_{i < j} v_{ij}\,\phi(r_{ij})\), where \(r_{ij}\) is the interparticle distance, \(v_{ij}\) is a quenched pair strength, and \(\phi\) is a smoothly truncated and shifted potential~\cite{Diamant2025}, \(\phi(r) = 1/r + \phi_{\mathrm{sm}}(r)\) for \(r \leq r_{c}\) and \(\phi(r) = 0\) beyond the cutoff \(r_{c}\), where the polynomial smoothing term \(\phi_{\mathrm{sm}}\) ensures that the potential and its first two derivatives vanish at \(r_{c}\) (Supplementary Sec.~I.A).

Disorder is introduced through quenched pair strengths \(v_{ij}\), sampled uniformly from \([v_{0}(1 - \delta), v_{0}(1 + \delta)]\). We use \(v_{0} = 25\) and \(\delta = 0.9\), corresponding to \(v_{ij} \in [ 2.5,47.5]\). Energies and temperatures are reported in reduced units with \(k_{B} = 1\). Because the \(1/r\) repulsion decays more slowly than \(r^{-d}\) in \(d = 2\) dimensions, the interactions are long ranged, and \(r_{c}\) controls their effective range. We define \(r_{c}^{*} = r_{c}/a_{0}\) and vary \(1.98 \leq r_{c}^{*} \leq 31.62\) (\(r_{c}^{*} = 1.98\), 3.95, 7.91, 15.81, and 31.62), with the upper limit \(r_{c} = L/2\) imposed by the minimum-image convention, while all other model and preparation parameters are held fixed. All results in the main text are ensemble averages over at least 16 independently prepared samples for each interaction range (Supplementary Sec.~I.C).

Equilibrium configurations are generated using swap Monte Carlo~\cite{Grigera2001,Ninarello2017}, combining particle displacements and pair-identity exchanges accepted according to the Metropolis criterion~\cite{Allen2017}. Liquids are cooled from \(T = 1.0\) to 0.01 in two stages and subsequently quenched to zero temperature using FIRE~\cite{Bitzek2006}; further protocol details are given in Supplementary Secs.~I.B and I.C. Each resulting inherent structure is characterized in its undeformed state through the static structure factor and the normal modes of its Hessian, and is then subjected to athermal quasistatic simple shear~\cite{Maloney2006,Lemaitre2006}: affine strain steps \(\delta\gamma = 10^{-4}\) under Lees--Edwards boundary conditions, each followed by energy minimization, up to \(\gamma = 120\%\). The analysis methods, namely the hyperuniformity index, vibrational softness and soft-spot connectivity, nonaffine response and shear modulus, yield-strain determination, plastic-event statistics, and topological-defect analysis, are described in Supplementary Sec.~II.

\section{Results}\label{sec:results}

\subsection{Increasing interaction range suppresses long-wavelength density fluctuations and delays yielding}\label{sec:res-yield}

\begin{figure}[!t]
\centering
\includegraphics[width=5.00in]{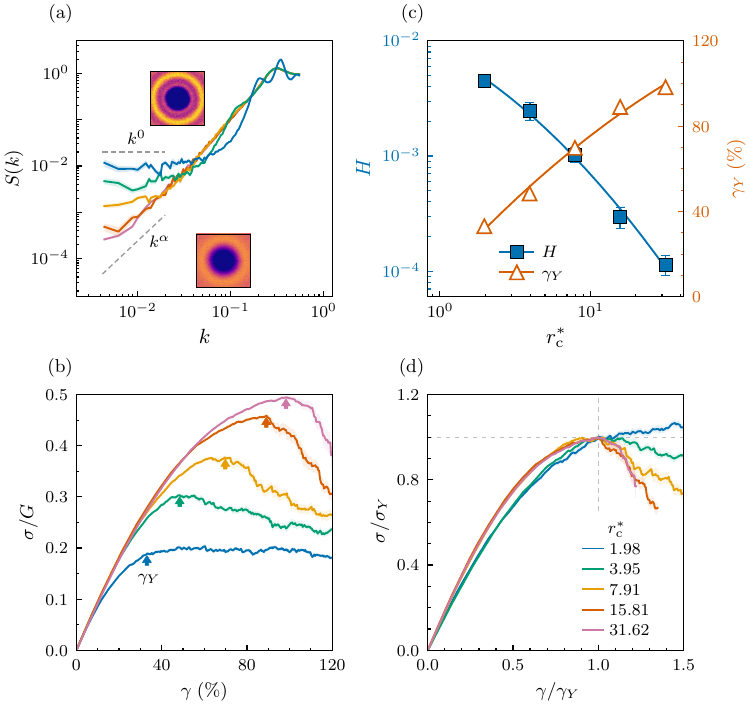}%
\caption{\textbf{Interaction range tunes long-wavelength structure and delays yielding.} \panel{a} Static structure factor \(S(k)\) for different reduced interaction cutoffs \(r_{c}^{*}\). Dashed lines indicate the low-\(k\) plateau (\(k^{0}\)) of the shortest-range system and the apparent low-\(k\) power-law behavior (\(k^{\alpha}\)) of the longest-range system. Insets show representative reciprocal-space scattering patterns for the two limiting interaction ranges (upper, \(r_{c}^{*} = 1.98\); lower, \(r_{c}^{*} = 31.62\)) on the same logarithmic color scale. \panel{b} Ensemble-averaged normalized stress-strain curves, \(\sigma/G\), for the same interaction ranges. Arrows mark the yield strains \(\gamma_{Y}\), determined from the unsmoothed ensemble-averaged curves using the steady-flow stress criterion for the shortest-range system and the stress maximum for the others (Supplementary Sec.~II.D). \panel{c} Hyperuniformity index \(H\) (squares, left axis) and yield strain \(\gamma_{Y}\) (triangles, right axis) versus \(r_{c}^{*}\). Lines are guides to the eye. \panel{d} Stress-strain curves rescaled by their yield coordinates, \(\gamma/\gamma_{Y}\) and \(\sigma/\sigma_{Y}\), with \(\sigma_{Y} = \sigma(\gamma_{Y})\); dashed lines mark \(\gamma/\gamma_{Y} = 1\) and \(\sigma/\sigma_{Y} = 1\). The curves show an approximate pre-yield collapse but separate beyond yielding. Shaded bands in b,d and error bars in c denote standard errors over independent samples.}
\label{fig:structure}
\end{figure}

We first establish interaction range as a continuous control parameter for long-wavelength structure. Increasing \(r_{c}^{*}\) progressively suppresses the static structure factor \(S(k)\) at low wave numbers while leaving the principal structural peak nearly unchanged (Fig.~\ref{fig:structure}a). The shortest-range system exhibits a finite low-\(k\) plateau characteristic of a conventional non-hyperuniform amorphous solid. With increasing \(r_{c}^{*}\), this plateau is progressively suppressed, and at the longest ranges \(S(k)\) continues to decrease toward the smallest accessible wave numbers. The resulting solids thus approach hyperuniformity over the accessible length scales while retaining amorphous particle-scale structure. To exclude finite-size artifacts, we verified using a fixed-\(r_{c}^{*}\) series with varying system size that the low-\(k\) suppression is governed by the physical interaction range rather than the cutoff-to-box-size ratio (Supplementary Sec.~I.D and Fig.~S1a). Moreover, the evolution of the extrapolated low-\(k\) limit \(S_{0}\), which together with the principal-peak height \(S(k_{p})\) defines the hyperuniformity index \(H \equiv S_{0}/S(k_{p})\)~\cite{Torquato2021} (Supplementary Sec.~II.A), along the pre-quench swap-Monte-Carlo cooling trajectories is broadly consistent with equilibrium predictions for truncated power-law repulsions, particularly at the longest interaction range (Supplementary Sec.~I.E and Fig.~S2).

The structural evolution is accompanied by a substantial delay in yielding. Across the interaction ranges studied, \(H\) decreases by approximately a factor of forty, while the yield strain \(\gamma_{Y}\) increases monotonically from approximately \(33\%\) to \(98\%\) (Fig.~\ref{fig:structure}b,c). Plotting \(\gamma_{Y}\) directly against \(H\) further reveals their systematic anticorrelation (Supplementary Fig.~S3a). The enhanced yield strain at long interaction range is not attributable to finite-size effects: at fixed \(r_{c}^{*}\), \(\gamma_{Y}\) remains comparably large for \(N = 1000\) and 4000 (97\% and 89\%, respectively; Supplementary Fig.~S1b). These results establish interaction range as a control parameter that simultaneously suppresses long-wavelength density fluctuations and delays macroscopic yielding.

Despite the nearly threefold increase in \(\gamma_{Y}\), the stress--strain curves approximately collapse over much of the pre-yield regime when stress and strain are normalized by their respective yield coordinates, \(\sigma_{Y}\) and \(\gamma_{Y}\) (Fig.~\ref{fig:structure}d). Beyond yielding, the curves separate, with longer-range systems exhibiting more pronounced stress relaxation. Thus, interaction range strongly shifts the characteristic strain scale of yielding while preserving a broadly similar pre-yield constitutive response. This raises a central question: how can solids with similar scaled pre-yield responses exhibit such different yield strains? To address this question, we next examine how interaction range reorganizes the spatial distribution and connectivity of regions susceptible to nonaffine deformation.

\subsection{Soft-landscape fragmentation links suppressed density fluctuations to delayed yielding}\label{sec:res-soft}

\begin{figure}[!t]
\centering
\makebox[\linewidth][c]{\includegraphics[width=6.69in]{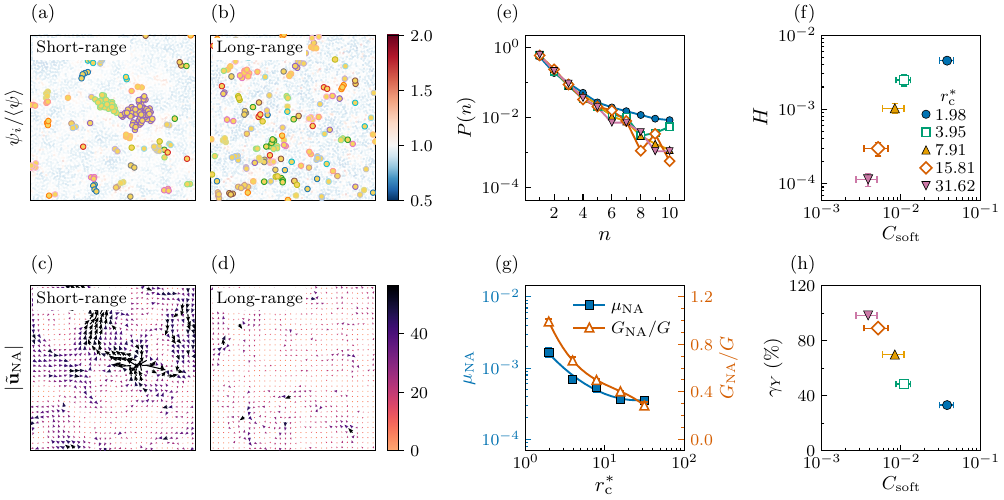}}%
\caption{\textbf{Fragmentation of the soft landscape links long-wavelength structure to delayed yielding.} \panel{a} and \panel{b} Normalized local vibrational softness, \(\psi_{i}/\langle\psi\rangle\), for the shortest-range \(\left( r_{c}^{*} = 1.98 \right)\) and longest-range \(\left( r_{c}^{*} = 31.62 \right)\) systems. Particles in the upper 5\% of the softness distribution are identified as soft particles and shown as yellow circles; their colored outlines distinguish connected clusters (Supplementary Sec.~II.B). \panel{c} and \panel{d} Coarse-grained linear nonaffine displacement fields under infinitesimal shear for the same systems, shown on a common scale. \panel{e} Soft-particle cluster-size distribution \(P(n)\), where \(n\) is the number of connected soft particles in a cluster, for all interaction ranges. \panel{f} Hyperuniformity index \(H\) versus the soft-connectivity measure \(C_{\mathrm{soft}} \equiv P(n > 10)\). \panel{g} Scalar linear nonaffinity \(\mu_{\mathrm{NA}}\) (filled squares, left axis) and relative nonaffine softening \(G_{\mathrm{NA}}/G\) (open triangles, right axis) versus \(r_{c}^{*}\), where \(G_{\mathrm{NA}} = G_{\mathrm{A}} - G\) is the reduction of the shear modulus \(G\) below its affine Born value \(G_{\mathrm{A}}\) (Supplementary Sec.~II.C). \panel{h} Yield strain \(\gamma_{Y}\) versus the undeformed soft-connectivity measure \(C_{\mathrm{soft}}\), on the same \(C_{\mathrm{soft}}\) axis as f. The \(r_{c}^{*}\) key in f applies to e, f, and h. Lines in e and g are guides to the eye; error bars denote standard errors over independent samples (horizontal: \(C_{\mathrm{soft}}\); vertical: \(H\), \(\mu_{\mathrm{NA}}\), and \(G_{\mathrm{NA}}/G\)). As in Fig.~\ref{fig:structure}c, \(\gamma_{Y}\) is determined from the ensemble-averaged stress--strain curve (Supplementary Sec.~II.D) and therefore carries no error bar.}
\label{fig:softness}
\end{figure}

To identify a microscopic signature of delayed yielding, we examine how interaction range reorganizes the spatial landscape of low-frequency vibrational softness. In the short-range glass, particles with high local vibrational softness \(\psi_{i}\), a measure of the low-frequency vibrational amplitude of particle \(i\)~\cite{Tong2014} (Supplementary Sec.~II.B), form extended, spatially connected regions, whereas in the long-range glass they are more dispersed and partitioned into smaller connected domains (Fig.~\ref{fig:softness}a,b). This structural reorganization is accompanied by a pronounced reduction in linear nonaffine relaxation. Under infinitesimal shear, the short-range glass exhibits extended, spatially correlated nonaffine displacement fields, whereas the long-range glass shows a substantially weaker and less spatially extended response (Fig.~\ref{fig:softness}c,d).

To quantify this reorganization, we examine the cluster-size distribution \(P(n)\) of the softest 5\% of particles, where soft particles closer than \(1.6a_{0}\) belong to the same cluster. Increasing \(r_{c}^{*}\) suppresses the large-\(n\) tail of \(P(n)\) (Fig.~\ref{fig:softness}e), indicating a reduced prevalence of large connected soft regions. We quantify this connectivity using the soft-connectivity measure \(C_{\mathrm{soft}} \equiv P(n > 10)\), which is positively correlated with the hyperuniformity index \(H\) (Fig.~\ref{fig:softness}f). Thus, stronger suppression of long-wavelength density fluctuations is accompanied by more fragmented soft regions. Because the fraction of selected soft particles is fixed at 5\%, this change reflects a reorganization of their spatial connectivity rather than a reduction in the number of selected soft particles. The weaker nonaffine response of the long-range glass is also borne out quantitatively: both the scalar linear nonaffinity \(\mu_{\mathrm{NA}}\), defined as the ratio of the summed squared nonaffine to affine particle displacements under infinitesimal shear, and the relative nonaffine softening \(G_{\mathrm{NA}}/G\) decrease substantially with increasing \(r_{c}^{*}\) (Fig.~\ref{fig:softness}g). Here \(G_{\mathrm{NA}} = G_{\mathrm{A}} - G\) denotes the reduction of the shear modulus \(G\) from its affine Born value \(G_{\mathrm{A}}\) due to nonaffine relaxation (Supplementary Sec.~II.C). Together, these results reveal a more fragmented soft landscape accompanied by substantially reduced linear nonaffine relaxation.

The mechanical significance of this reorganization becomes apparent when the undeformed soft landscape is compared with the subsequent yielding response. Remarkably, \(C_{\mathrm{soft}}\), extracted entirely from the initial low-frequency vibrational landscape, systematically correlates with the macroscopic yield strain: \(\gamma_{Y}\) increases as \(C_{\mathrm{soft}}\) decreases (Fig.~\ref{fig:softness}h). Together, these observations point to the spatial connectivity of softness, rather than the fixed fraction of soft particles, as a key microscopic link between long-wavelength structural uniformity and delayed yielding. We next test whether this fragmentation of the soft landscape is accompanied by reduced collective participation in the irreversible plastic rearrangements that precede macroscopic yielding.

\subsection{Longer interaction ranges reduce collective participation in major plastic events}\label{sec:res-plastic}

\begin{figure}[!t]
\centering
\makebox[\linewidth][c]{\includegraphics[width=6.69in]{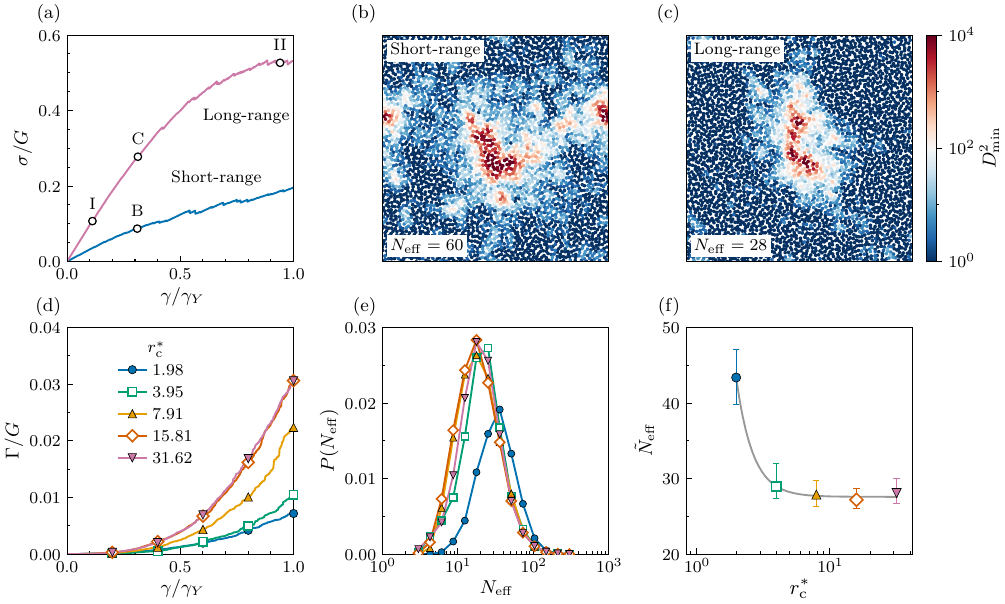}}%
\caption{\textbf{Increasing interaction range suppresses collective participation in major plastic events.} \panel{a} Representative normalized stress--strain curves, \(\sigma/G\), versus \(\gamma/\gamma_{Y}\) for the shortest-range (\(r_{c}^{*} = 1.98\)) and longest-range (\(r_{c}^{*} = 31.62\)) systems. Open circles mark the plastic events B and C, shown in b and c, and the events I and II of Fig.~\ref{fig:topology}. \panel{b} and \panel{c} Particle-resolved \(D_{\mathrm{min}}^{2}\) fields for representative pre-yield plastic events of the two systems, both among the largest 25\% of stress drops of their system, at the same reduced strain \(\gamma/\gamma_{Y} = 0.31\), on the same logarithmic color scale; the participation numbers \(N_{\mathrm{eff}}\) are given in the panels. \panel{d} Ensemble-averaged cumulative plastic dissipation density \(\Gamma/G\) during loading for all interaction ranges. \panel{e} Probability distribution \(P(N_{\mathrm{eff}})\) of the effective participation number for the largest 25\% of pre-yield stress-drop events (\(\gamma \leq 0.9\gamma_{Y}\)), i.e., the major (mechanically significant) plastic events. \panel{f} Characteristic participation number \({\widetilde{N}}_{\mathrm{eff}}\), extracted from the distributions in e, versus \(r_{c}^{*}\); error bars denote 95\% configuration-bootstrap confidence intervals. The reduction is robust to retaining the largest 10--50\% of stress-drop events across the pre-yield strain windows examined (Supplementary Fig.~S4). Statistics over all resolved events show no universal suppression of the high-\(N_{\mathrm{eff}}\) tail (Supplementary Fig.~S5). The line in f is a guide to the eye.}
\label{fig:plastic}
\end{figure}

The suppression of collective linear nonaffine relaxation raises the question of how interaction-range tuning affects the irreversible rearrangements that develop under finite-strain loading. Discrete stress drops occur throughout the pre-yield regime, well before \(\gamma_{Y}\), for all interaction ranges, as illustrated for the shortest- and longest-range systems in Fig.~\ref{fig:plastic}a, demonstrating that plastic activity persists despite delayed yielding. Representative events from the largest 25\% of stress drops of each system, selected at comparable reduced strain near \(\gamma/\gamma_{Y} = 0.31\), illustrate a pronounced difference in spatial organization: the short-range event involves spatially distributed nonaffine motion with several secondary sites, whereas the long-range event is dominated by a more compact region of intense rearrangement (Fig.~\ref{fig:plastic}b,c).

Plastic activity also remains appreciable when accumulated over the loading trajectory. The cumulative plastic dissipation density \(\Gamma/G\), where \(\Gamma\) is the work done by the imposed shear minus the accompanying change in potential energy (Supplementary Sec.~II.E), increases continuously toward yielding for all interaction ranges and is not systematically reduced in longer-range systems when compared at the same reduced strain (Fig.~\ref{fig:plastic}d). Thus, the pronounced delay of yielding cannot be attributed to a uniform reduction in pre-yield plastic activity. Instead, these observations motivate us to distinguish the overall occurrence of plastic rearrangements from the spatial collectivity of mechanically significant events, which we define as the 25\% of events with the largest stress drops \(|\Delta(\sigma/G)|\) among those occurring at \(\gamma \leq 0.9\gamma_{Y}\), selected separately for each interaction range (Supplementary Sec.~II.E).

We therefore condition the event statistics on stress-drop magnitude and examine the effective participation number \(N_{\mathrm{eff}}\), which estimates how many particles take part in an event from the Falk--Langer~\cite{Falk1998} nonaffine displacements \(D^{2}_{\mathrm{min},i}\) of the particles, \(N_{\mathrm{eff}} = (\sum_{i} D^{2}_{\mathrm{min},i})^{2}/\sum_{i}(D^{2}_{\mathrm{min},i})^{2}\) (Supplementary Sec.~II.E). For the largest 25\% of pre-yield stress-drop events, \(P\left( N_{\mathrm{eff}} \right)\) shifts toward smaller participation numbers from the shortest-range glass to the longer-range glass (Fig.~\ref{fig:plastic}e). The characteristic participation \({\widetilde{N}}_{\mathrm{eff}}\), the median of \(N_{\mathrm{eff}}\) over these events, decreases from about 43 in the shortest-range glass to about 27--29 at longer range (Fig.~\ref{fig:plastic}f), indicating reduced collective participation in mechanically significant rearrangements. Notably, most of this reduction occurs between the two shortest interaction ranges, beyond which \({\widetilde{N}}_{\mathrm{eff}}\) remains nearly unchanged despite further increases in \(r_{c}^{*}\). This conclusion is robust to the event-selection criterion: when the retained fraction is varied from 10\% to 50\%, the characteristic participation of short-range events remains 1.1--2.1 times that of long-range events across the pre-yield strain windows examined, and 1.6--2.1 times below \(\gamma/\gamma_{Y} = 0.9\) (Supplementary Fig.~S4). We therefore use the largest 25\% as a representative population of mechanically significant events.

Importantly, this trend does not extend uniformly to all plastic activity. When all resolved events are included, the high-\(N_{\mathrm{eff}}\) tail shows no simple monotonic ordering with interaction range; at sufficiently large \(N_{\mathrm{eff}}\), long-range systems can even exhibit a higher tail probability (Supplementary Fig.~S5a--c). These high-participation events are predominantly weak in stress-drop magnitude, demonstrating that spatial participation alone is not equivalent to mechanical significance. Increasing interaction range therefore does not eliminate plasticity or uniformly suppress spatially extended motion. Nor does it reduce how often plastic events occur: before yielding, the number of resolved events per 1\% strain varies between about 1.3 and 2.4 without a systematic trend with \(r_{c}^{*}\), so that the longest-range systems accumulate about three times as many events as the shortest-range system before they yield (Supplementary Fig.~S5e). Rather, it preferentially reduces collective participation in the mechanically significant events, the large stress drops that connect local plasticity to macroscopic yielding.

Across successive strain windows, these mechanically significant events generally become more collective as yielding is approached; at the longest interaction range their participation remains lower than at the shortest range in every window, although the difference narrows close to yielding (Supplementary Fig.~S5f). Together with the fragmentation of the undeformed soft landscape and the reduction of linear nonaffine relaxation in Fig.~\ref{fig:softness}, these results support a physical picture of two competing tendencies: loading promotes increasingly collective plastic rearrangements, whereas longer-ranged interactions hinder their development. Delayed yielding can therefore be understood as a frustration of the progression from local plasticity toward collective failure. However, the saturation of \({\widetilde{N}}_{\mathrm{eff}}\) beyond \(r_{c}^{*} = 3.95\), despite the continued increase in \(\gamma_{Y}\) (Fig.~\ref{fig:structure}c), indicates that reduced participation in major plastic events cannot alone account for the full delay of yielding.

\subsection{Topological reorganization accompanies the progression from local plasticity toward collective yielding}\label{sec:res-topo}

\begin{figure}[!t]
\centering
\makebox[\linewidth][c]{\includegraphics[width=6.00in]{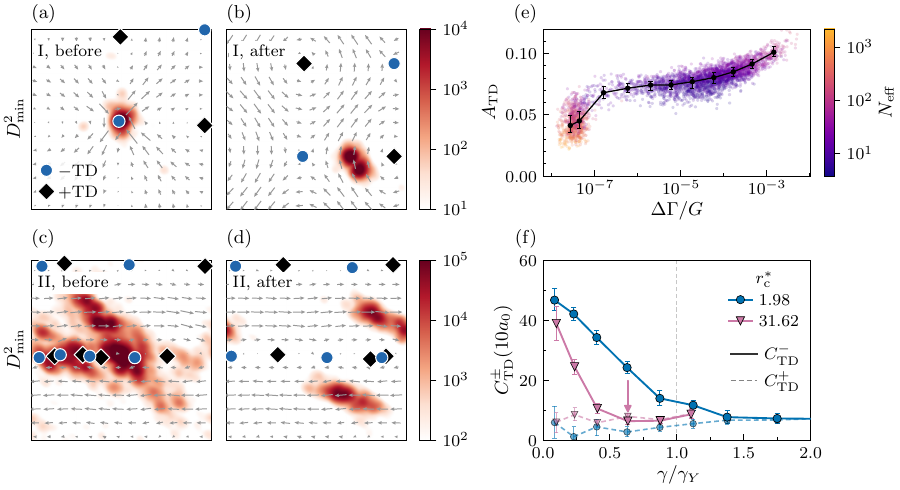}}%
\caption{\textbf{Topological reorganization accompanies the evolution from localized plastic instabilities toward collective deformation.} \panel{a}--\panel{d} Representative early pre-yield (a,b) and near-yield (c,d) plastic events I and II in the long-range system (\(r_{c}^{*} = 31.62\)), marked on the stress--strain curve in Fig.~\ref{fig:plastic}a, at \(\gamma/\gamma_{Y} \approx 0.11\) and 0.94; they are two distinct events, not one structure followed through loading. Colors show \(D_{\mathrm{min}}^{2}\) on a logarithmic scale spanning three decades for each event (\(10^{1}\)--\(10^{4}\) in a,b and \(10^{2}\)--\(10^{5}\) in c,d, so that colors cannot be compared between the two events), with Gaussian-coarse-grained eigenvectors of the lowest physical mode (before the event) or of its best-overlap partner mode (after the event; Supplementary Sec.~II.G) overlaid on every second grid point; negative and positive topological defects (TDs) are marked by blue circles and black diamonds, respectively. Each pair shows configurations immediately before and after the corresponding plastic event; after the event, the background is the \(D_{\mathrm{min}}^{2}\) field of the next catalogued event (Supplementary Sec.~II.G). \panel{e} Normalized topological activity \(A_{\mathrm{TD}}\) versus normalized plastic-energy release \(\Delta\Gamma/G\) for individual pre-yield events of the long-range system, colored by the effective participation number \(N_{\mathrm{eff}}\). Black circles are medians over 0.5-decade bins of \(\Delta\Gamma/G\), with bars spanning the 25--75\% range. \panel{f} Strain-resolved integrated spatial correlations \(C_{\mathrm{TD}}^{+}\) (dashed) and \(C_{\mathrm{TD}}^{-}\) (solid) between plastic-event cores and positive and negative TDs, respectively, for the shortest- and longest-range systems (\(r_{c}^{*}\)\(= 1.98\) and 31.62). The arrow marks where \(C_{\mathrm{TD}}^{-}\) of the long-range system reaches its \(C_{\mathrm{TD}}^{+}\) level, i.e., the loss of charge selectivity. The qualitative strain dependence is robust to the integration cutoff (Supplementary Fig.~S9). The dashed vertical line in f marks yielding. Error bars in f denote 95\% configuration-bootstrap confidence intervals.}
\label{fig:topology}
\end{figure}

Finally, we examine how the topology of the low-frequency mechanical landscape reorganizes as deformation progresses toward yielding. During early loading, representative plastic events are localized and occur near negative topological defects embedded in approximately quadrupolar polarization fields (Fig.~\ref{fig:topology}a,b). By contrast, a large event near yielding involves a spatially extended low-frequency structure containing multiple defects (Fig.~\ref{fig:topology}c,d). A similar contrast between localized early events and extended, multi-defect structures after yielding is observed in the shortest-range system (Supplementary Fig.~S6). Importantly, a weighted superposition of the ten lowest-frequency modes recovers the same qualitative localized-to-extended reorganization at both limiting interaction ranges (Supplementary Fig.~S7), indicating that this spatial organization is neither an artifact of selecting a single eigenmode nor specific to the longest-range system.

To quantify how plastic events reorganize the low-frequency defect landscape, we introduce the normalized topological activity \(A_{\mathrm{TD}}\), which measures the fraction of the coarse-grained defect density that changes across an event, ranging from zero for an unchanged defect field to unity for complete turnover (Supplementary Sec.~II.G). In the longest-range system, \(A_{\mathrm{TD}}\) increases systematically with the normalized plastic-energy release \(\Delta\Gamma/G\) over more than five decades (Fig.~\ref{fig:topology}e). The median \(A_{\mathrm{TD}}\) rises from approximately 0.04 for the weakest events to 0.10 for the strongest, with a Spearman rank correlation of \(r_{s} = 0.87\) (Supplementary Sec.~II.G). Although modest in magnitude, this increase is highly systematic and is observed across all five interaction ranges (Supplementary Fig.~S8a).

The relationship between topological activity and spatial participation is more nuanced. In the longest-range system, approximately one quarter of the resolved events have energy releases below \(\Delta\Gamma/G = 10^{-7}\) and stress drops just above the detection threshold. Despite their unusually large effective participation numbers (median \(N_{\mathrm{eff}} \approx 230\)), these events produce little topological change (median \(A_{\mathrm{TD}} \approx 0.044\); Supplementary Fig.~S8b,c). For the remaining events, \(A_{\mathrm{TD}}\) increases with both \(N_{\mathrm{eff}}\) and \(\Delta\Gamma/G\), indicating that spatial participation and energy release both contribute to topological reorganization when mechanically negligible events are excluded. The most energetic events (\(\Delta\Gamma/G \gtrsim 10^{-3}\)) exhibit substantially stronger topological reorganization (median \(A_{\mathrm{TD}} \approx 0.10\)), involve appreciable particle participation (median \(N_{\mathrm{eff}} \approx 80\)), and occur predominantly closer to yielding (median \(\gamma/\gamma_{Y} \approx 0.84\)). Thus, large spatial participation does not necessarily imply substantial topological reorganization: mechanically weak, spatially extended events can leave the low-frequency defect landscape nearly unchanged. This distinction complements Fig.~\ref{fig:plastic}, where spatially extended but mechanically weak events persist despite the reduced collective participation of major stress-drop events at longer interaction range.

The spatial association between topological defects and plasticity also changes systematically with deformation. We characterize this association using the integrated defect--core correlations \(C_{\mathrm{TD}}^{-}\) and \(C_{\mathrm{TD}}^{+}\), which quantify the spatial enrichment of negative and positive topological defects near plastic-event cores, respectively (Fig.~\ref{fig:topology}f; Supplementary Sec.~II.H). During early loading, negative defects are strongly enriched near subsequent rearrangement cores, whereas positive defects exhibit much weaker correlations. This pronounced charge selectivity progressively diminishes under shear, but its evolution depends on interaction range. In the shortest-range system, \(C_{\mathrm{TD}}^{-}\) decreases gradually and approaches the level of \(C_{\mathrm{TD}}^{+}\) only around yielding. In the longest-range system, the two become comparable already at \(\gamma/\gamma_{Y} \approx 0.6\), substantially before macroscopic yielding (Fig.~\ref{fig:topology}f, arrow). The loss of charge selectivity is therefore not uniquely tied to the yield point, even though the long-range system yields at a much larger absolute strain. The decrease in negative-defect enrichment is observed across all interaction ranges and remains qualitatively robust when the integration cutoff is varied (Supplementary Fig.~S9). Together with the representative low-frequency fields in Fig.~\ref{fig:topology}a--d, these results reveal a change from strongly charge-selective, localized defect environments toward more spatially extended organizations in which plastic activity is less strongly associated with a particular defect charge.

Together, these observations provide a topological counterpart to the mechanical reorganization identified in Figs.~\ref{fig:softness} and \ref{fig:plastic}. The approach to yielding involves not only changes in the spatial participation of plastic events, but also a reorganization of the underlying low-frequency mechanical landscape. Early localized instabilities exhibit strong negative-defect associations, whereas large rearrangements near yielding involve more extended, multi-defect structures and weaker charge selectivity. The earlier loss of charge selectivity in the longest-range system further shows that topological reorganization and macroscopic yielding need not occur at the same reduced strain. Combined with the fragmentation of the undeformed soft landscape and the reduced collective participation of mechanically significant events, these findings support a physical picture in which longer-ranged interactions hinder the development of collective deformation while allowing local plastic activity and its associated topological reorganization to persist.

\section{Discussion}\label{sec:discussion}

The central implication of our results is that increasing interaction range delays yielding not by eliminating pre-yield plastic activity, but by changing how local instabilities organize into collective rearrangements with large stress drops. At a fixed selection fraction of 5\%, the spatial organization of the softest particles changes markedly: increasing interaction range fragments extended soft regions and substantially reduces linear nonaffine relaxation. Remarkably, the connectivity of this undeformed soft landscape systematically correlates with the eventual yield strain, linking long-wavelength structural organization to macroscopic failure through the spatial organization of softness. These findings highlight the spatial connectivity of soft regions, rather than merely the number of particles classified as soft, as a key microscopic correlate of delayed yielding.

This distinction persists beyond linear response. Irreversible rearrangements occur throughout the pre-yield regime, and neither cumulative plastic dissipation nor the statistics of all resolved events shows a simple monotonic suppression with interaction range. The systematic difference instead emerges among mechanically significant events: large stress-drop rearrangements recruit fewer particles at longer interaction range, whereas spatially extended but mechanically weak rearrangements can persist. This separation demonstrates that spatial participation alone is not equivalent to mechanical significance and is robust to the fraction of stress-drop events retained. Moreover, mechanically significant events generally become more collective as yielding is approached, while longer-ranged interactions keep their participation lower, although the difference narrows close to yielding. Delayed yielding can therefore be viewed as a frustration of the progression from local plasticity toward collective failure: local rearrangements persist, but collective participation among mechanically significant events is reduced. Importantly, the characteristic participation of these events saturates beyond the shortest interaction range, whereas the yield strain continues to increase. Reduced event participation is therefore one manifestation of enhanced mechanical stability, rather than a complete explanation of its interaction-range dependence. The continued evolution of soft-region connectivity and nonaffine relaxation suggests that the broader organization of the mechanical landscape also matters.

The topology of the low-frequency landscape provides a complementary signature of this local-to-collective reorganization. During early loading, negative topological defects are preferentially associated with localized rearrangement cores embedded in approximately quadrupolar soft structures. This charge-selective association weakens with increasing deformation, while representative events near yielding exhibit more extended, multi-defect low-frequency structures. Notably, the negative-defect selectivity becomes weak well before yielding in the longest-range system, whereas it persists until much closer to yielding in the shortest-range system. Thus, the loss of charge selectivity is not itself a universal indicator of imminent macroscopic failure. At the event level, topological reorganization increases systematically with released plastic energy, whereas spatially extended rearrangements that release almost no energy leave the defect structure nearly unchanged, reinforcing the distinction between spatial extent and mechanical significance. These observations indicate that topological reorganization accompanies the evolution of plasticity without being uniquely synchronized with the macroscopic yield point. Together with the fragmentation of the undeformed soft landscape, they support a picture in which the spatial organization of mechanical susceptibility influences the development of collective nonaffine deformation and ultimately the yielding of disordered solids.

This mechanism differs from routes reported for hyperuniform solids with strongly depleted low-frequency spectra and nearly affine mechanical responses~\cite{Wang2025a,Fan2026}, which were generated through explicit structural optimization. Here, suppression of long-wavelength density fluctuations emerges through equilibration and quenching, without geometric optimization or an imposed target structure. For truncated power-law repulsions, screening arguments predict a low-\(k\) plateau that decreases with increasing interaction range~\cite{Diamant2025}, and the longest-range system closely follows this equilibrium prediction over part of its cooling trajectory, with deviations emerging at lower temperatures (Supplementary Fig.~S2). The structural trend therefore has a clear equilibrium basis, although how vitrification modifies this relation, particularly at shorter interaction ranges, remains unresolved. Our results thus identify a thermally prepared route toward enhanced mechanical stability in amorphous solids without crystallization or geometric optimization (for steeper \(1/r^{2}\) and \(1/r^{3}\) repulsions, only qualitative stress--strain comparisons are available; Supplementary Fig.~S10): suppressing long-wavelength density fluctuations is accompanied by fragmentation of the soft landscape, reduced linear nonaffine relaxation, and a diminished tendency for major plastic events to involve collective motion. More broadly, the results suggest that the spatial connectivity of mechanical softness is an important organizing principle for understanding how local plasticity develops into macroscopic failure.

\section*{Supplementary Material}

The Supplementary Material provides the explicit smoothing coefficients of the truncated IPL potential and the full swap Monte Carlo and annealing protocols (Sec.~I), together with the definitions and computational details of all analysis methods (Sec.~II). Supplementary Fig.~S1 presents a system-size check at fixed interaction range; Supplementary Fig.~S2 compares \(S_{0}\) along the cooling schedule with the truncated power-law prediction; Supplementary Fig.~S3 shows \(\gamma_{Y}\) versus \(H\) and tests the soft-connectivity measure against the cluster-size threshold; Supplementary Figs.~S4 and S5 test the participation-number comparison against the retained fraction of events and against the inclusion of all resolved events, and Supplementary Fig.~S5e gives the pre-yield event density; Supplementary Fig.~S6 repeats the real-space event view of Fig.~\ref{fig:topology}a--d for the short-range system; Supplementary Fig.~S7 superposes the ten lowest modes for the long- and short-range systems; Supplementary Fig.~S8 extends the \(A_{\mathrm{TD}}\)--\(\Delta\Gamma\) relation of Fig.~\ref{fig:topology}e to all five interaction ranges and separates the roles of energy release and participation; Supplementary Fig.~S9 tests the defect--core correlations against the integration cutoff; and Supplementary Fig.~S10 compares the stress--strain response for different interaction exponents.

\begin{acknowledgments}
We thank K. Chen, D. S. Dean, H. Diamant, J. Horbach, and R. K. Maharana for their insightful comments and fruitful discussions. Z.H., C.L., and L.X. acknowledge support from the National Natural Science Foundation of China (NSFC; Grant Nos. 12535001, 11935002, and 11525520). E.C.O. acknowledges support from the NSFC (Grant Nos. 12374221 and 12361141816). We acknowledge computational resources provided by the TianHe-1A supercomputer and the High Performance Computing Platform of Peking University.
\end{acknowledgments}

\section*{Author Declarations}

\subsection*{Conflict of Interest}

The authors have no conflicts to disclose.

\subsection*{Author Contributions}

L.X. and E.C.O. designed and supervised the project. Z.H. and C.L. performed the simulations. Z.H., C.L., and E.C.O. developed the codes. All authors analyzed the data and discussed the results. All authors wrote and revised the manuscript.

\section*{Data Availability}

The data that support the findings of this study are available from the corresponding author upon reasonable request.

\bibliography{refs}

\end{document}


\title{Supplementary Material for\\ Hyperuniformity Disrupts Collective Softness and Delays Yielding in Disordered Solids}

\author{Zhiyuan Huang}
\affiliation{International Center for Quantum Materials, School of Physics,\\ Peking University, Beijing 100871, China}

\author{Chonhei Lo}
\affiliation{International Center for Quantum Materials, School of Physics,\\ Peking University, Beijing 100871, China}

\author{Erdal C. Oğuz}
\email[E-mail: ]{ecoguz@iphy.ac.cn (E.C.O.)}
\affiliation{Key Laboratory of Soft Matter Physics, Institute of Physics,\\ Chinese Academy of Sciences, Beijing 100190, China}

\author{Limei Xu}
\email[E-mail: ]{limei.xu@pku.edu.cn (L.X.)}
\affiliation{International Center for Quantum Materials, School of Physics,\\ Peking University, Beijing 100871, China}
\affiliation{Interdisciplinary Institute of Light-Element Quantum Materials\\ and Research Center, Peking University, \mbox{Beijing 100871, China}}
\affiliation{Collaborative Innovation Center of Quantum Matter,\\ Beijing 100871, China}
\affiliation{Sino-Russian Association of Fundamental Sciences, Physics Center,\\ Beijing 100871, China}%

\maketitle

\section*{I. Interaction model and sample preparation}

\subsection*{A. Two-dimensional disordered inverse-power-law model}

We consider a two-dimensional system of \(N\) particles in a square box of side length \(L = (N/\rho)^{1/2}\), subject to periodic boundary conditions. The total potential energy is
\begin{equation}\Phi = \sum_{i < j} v_{ij}\phi\left( r_{ij} \right).\end{equation}
Here \(r_{ij}\) denotes the distance between particles \(i\) and \(j\). The symmetric interaction amplitudes \(v_{ij} = v_{ji}\) are independently drawn for each unordered particle pair from
\begin{equation}v_{ij} = v_{0}\xi_{ij},\ \xi_{ij} \sim \mathcal{U}(1 - \delta,1 + \delta),\ \ v_{ii} = 0,\end{equation}
where \(\mathcal{U}(a,b)\) denotes the uniform distribution on the interval \([a,b]\), with \(v_{0} = 25\) and \(\delta = 0.9\), yielding a uniform distribution of interaction amplitudes over \([2.5, 47.5]\). These quenched amplitudes constitute the sole explicit source of disorder in the model. For each sample, the interaction matrix \(\left\{ v_{ij} \right\}\) is generated once and subsequently held fixed throughout sample preparation and all structural, vibrational, and mechanical characterization.

The pair interaction follows a truncated and smoothed inverse-power-law form,
\begin{equation}\phi(r) = \left\{ \begin{matrix}
r^{- s} + c_{0} + c_{2}r^{2} + c_{4}r^{4}, & r \leq r_{c}, \\
0, & r > r_{c}.
\end{matrix} \right.\ \end{equation}
The smoothing coefficients of the polynomial term \(\phi_{\mathrm{sm}}(r) = c_{0} + c_{2}r^{2} + c_{4}r^{4}\) used in the main text are
\begin{equation}c_{0} = - \left\lbrack 1 + \frac{s(s + 6)}{8} \right\rbrack r_{c}^{- s},\quad c_{2} = \frac{s(s + 4)}{4}r_{c}^{- s - 2},\quad c_{4} = - \frac{s(s + 2)}{8}r_{c}^{- s - 4}.\end{equation}
These coefficients are chosen such that \(\phi\left( r_{c} \right) = \phi'\left( r_{c} \right) = \phi''\left( r_{c} \right) = 0\), ensuring that the pair potential and its first two derivatives vanish continuously at the cutoff. This smoothness is particularly important for evaluating the Hessian and its low-frequency eigenmodes, as well as for maintaining a continuous force and stiffness response during athermal quasistatic shear. Unless stated otherwise, throughout this work we use the inverse-power-law exponent \(s = 1\).

The simulation parameters are summarized in Table~\ref{tab:params}. Interaction cutoffs are specified in the simulations by the ratio \(r_{c}/L\). For the main systems, \(N = 4000\) and \(\rho = 0.002\), giving \(L = (N/\rho)^{1/2} \simeq 1414.21\) and the characteristic interparticle spacing \(a_{0} \equiv \rho^{- 1/2} \simeq 22.36\). To compare interaction ranges in units of the mean particle spacing, we define the reduced cutoff \(r_{c}^{*} \equiv r_{c}/a_{0}\). The five cutoff ratios \(r_{c}/L = 0.03125\), 0.0625, 0.125, 0.25, and 0.5 correspond to \(r_{c}^{*} = 1.98\), 3.95, 7.91, 15.81, and 31.62, respectively. Unless otherwise specified, interaction ranges reported in the main text and Supplementary Material are expressed in terms of \(r_{c}^{*}\).

\begin{table}[!htb]
\caption{Model parameters and simulation settings used for swap-Monte-Carlo preparation. The final two rows list the five interaction cutoffs investigated in the main text.}
\label{tab:params}
\begin{ruledtabular}
\begin{tabular}{ll}
Parameter & Value \\
\hline
Number of particles, \(N\) & 4000 \\
Number density, \(\rho\) & 0.002 \\
Box length, \(L\) & 1414.21 \\
Mean interparticle spacing, \(a_{0}\) & 22.36 \\
IPL exponent, \(s\) & 1 \\
Interaction scale, \(v_{0}\) & 25 \\
Disorder amplitude, \(\delta\) & 0.9 \\
Swap-attempt probability, \(p_{s}\) & 0.2 \\
Initial displacement scale, \(\delta r_{0}/a_{0}\) & 0.2 \\
Cutoff ratio, \(r_{c}/L\) & 0.03125, 0.0625, 0.125, 0.25, 0.5 \\
Reduced cutoff, \(r_{c}^{*} = r_{c}/a_{0}\) & 1.98, 3.95, 7.91, 15.81, 31.62 \\
\end{tabular}
\end{ruledtabular}
\end{table}

\subsection*{B. Swap Monte Carlo protocol}

Initial particle positions are sampled independently and uniformly within the periodic simulation box. For each sample, an independent interaction matrix \(\left\{ v_{ij} \right\}\) is generated as described in Sec.~A and remains quenched throughout the simulation.

Each Monte Carlo sweep consists of \(N\) attempted updates, with one particle selected uniformly at random for each attempt. With probability \(p_{s} = 0.2\), a second distinct particle is selected uniformly at random, and the interaction identities of the two particles are exchanged. With probability \(1 - p_{s} = 0.8\), a translational move is attempted instead, with the two Cartesian components of the trial displacement sampled independently and uniformly from \([ - \delta r,\delta r]\).

Both move types are accepted according to the Metropolis probability
\begin{equation}P_{\mathrm{acc}} = \min[ 1,\exp( - \beta\Delta \Phi)],\end{equation}
where \(\Delta \Phi\) is the total energy change associated with the trial update and \(T\) is the temperature in energy units (using \(k_{B} = 1\), \(\beta = 1/T\)).

At the beginning of each temperature stage, the displacement scale is reset to \(\delta r = \delta r_{0} = 0.2a_{0}\). The acceptance ratio of translational moves is evaluated over successive windows of 1000 Monte Carlo sweeps. If the acceptance ratio falls below 0.3, \(\delta r\) is multiplied by 0.75; if it exceeds 0.6, \(\delta r\) is multiplied by 1.25. Otherwise, \(\delta r\) remains unchanged. Swap attempts are excluded from this adaptive adjustment.

\subsection*{C. Cooling schedule and inherent structures}

The sample preparation protocol follows the cooling schedule summarized in Table~\ref{tab:cooling}. Each sample is initially equilibrated at \(T = 1.0\) for \(2 \times 10^{4}\) Monte Carlo sweeps. The resulting configuration is then cooled sequentially through \(T = 0.5\), 0.4, 0.3, 0.2, with \(10^{5}\) sweeps performed at each temperature.

Starting from the final configuration at \(T = 0.2\), the system is further cooled through \(T = 0.10, 0.09, \ldots, 0.01\), with \(2 \times 10^{5}\) sweeps at each temperature. At every stage, the final configuration serves as the initial configuration for the subsequent temperature. Configurations are saved at every 1000 Monte Carlo sweeps.

The final configurations at \(T = 0.01\) are quenched to zero temperature using the fast inertial relaxation engine (FIRE) energy minimization algorithm. The resulting inherent structures are used for all structural, vibrational, and mechanical analyses presented in the main text. Independent random-number seeds are used for each preparation trajectory. Unless otherwise specified, ensemble averages are calculated over 18 independently prepared samples for each interaction range. The structure factor \(S(k)\) and the hyperuniformity index \(H\) are averaged over 16, 16, 34, 16, and 72 samples for \(r_{c}^{*} = 1.98\), 3.95, 7.91, 15.81, and 31.62, respectively.

\begin{table}[!htb]
\caption{Cooling schedule used to prepare the samples.}
\label{tab:cooling}
\begin{ruledtabular}
\begin{tabular}{lll}
Stage & Temperatures & Sweeps per temperature \\
\hline
High-temperature relaxation & 1.0 & \(2 \times 10^{4}\) \\
Intermediate cooling & 0.5, 0.4, 0.3, 0.2 & \(1 \times 10^{5}\) \\
Low-temperature cooling & 0.10, 0.09, . . ., 0.01 & \(2 \times 10^{5}\) \\
\end{tabular}
\end{ruledtabular}
\end{table}

\subsection*{D. System-size dependence at fixed interaction range}

In the main-text simulations, the interaction range is varied at fixed system size, with the largest cutoff reaching \(r_{c}/L = 0.5\). To assess whether the observed structural and mechanical trends are influenced by the cutoff-to-box ratio, we performed an additional system-size test at fixed reduced interaction range \(r_{c}^{*}\).

Systems of different sizes, \(N = 1000\), 4000, and 8000, were prepared at the same \(r_{c}^{*} = 15.81\) (corresponding to \(r_{c} = 353.55\) at \(\rho = 0.002\)), using the interaction potential, disorder distribution, and cooling protocol employed for the main-text systems. Along this series, \(r_{c}/L\) decreases from 0.5 for the smallest system (\(N = 1000\)) to 0.177 for \(N = 8000\), while \(r_{c}^{*}\) remains unchanged. The \(N = 4000\) system in this series is identical to the corresponding system in the main-text dataset (\(r_{c}^{*} = 15.81\)).

\begin{figure}[!t]
\centering
\includegraphics[width=4.75in]{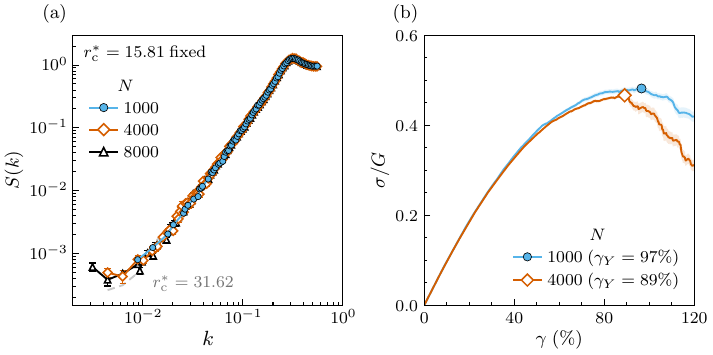}
\caption{\textbf{System-size dependence at fixed interaction range.} All systems have the same reduced interaction cutoff, \(r_{c}^{*} = 15.81\), while the cutoff-to-box ratio \(r_{c}/L\) decreases with system size. \panel{a} Static structure factor \(S(k)\) for \(N = 1000\), 4000, and 8000, calculated using the same wavevector sampling and radial binning as in Fig.~1a. The curves show close agreement over their common accessible wave-number range, including the suppression of low-\(k\) density fluctuations. The gray dashed curve shows the longest-range main-text system (\(r_{c}^{*} = 31.62\)) for comparison. \panel{b} Ensemble-averaged normalized stress-strain curves, \(\sigma/G\), for \(N = 1000\) and 4000. Symbols indicate the yield strains \(\gamma_{Y} = 97\%\) and 89\%, respectively; shaded bands represent standard errors of the mean. The two yield strains agree to within 10\%. Athermal quasistatic shear uses a strain increment of \(\delta\gamma = 5 \times 10^{- 4}\) for \(N = 1000\) (38 samples) and \(10^{- 4}\) for \(N = 4000\) (18 samples).}
\label{figS:sizecheck}
\end{figure}

The resulting static structure factors exhibit close agreement over their common accessible wave-number range (Fig.~\ref{figS:sizecheck}a). In particular, the suppression of low-\(k\) density fluctuations remains essentially unchanged as \(r_{c}/L\) decreases, and the extrapolated hyperuniformity indices agree within their uncertainties. For comparison, the longest-range system in the main-text series (\(r_{c}^{*} = 31.62\), \(N = 4000\)) exhibits stronger low-\(k\) suppression, demonstrating that the structural changes induced by increasing the physical interaction range are distinguishable from those associated with changing system size at fixed \(r_{c}^{*}\).

The mechanical response exhibits similar robustness (Fig.~\ref{figS:sizecheck}b). Athermal quasistatic shear simulations were performed for \(N = 1000\) and 4000; the resulting yield strains remain comparatively large (97\% and 89\%) despite the twofold variation in \(r_{c}/L\).

Together, these results show that both the suppression of long-wavelength density fluctuations and the enhanced yield strain persist when system size is varied independently at fixed physical interaction range. The structural and mechanical trends reported in Fig.~1 therefore cannot be attributed solely to the interaction cutoff approaching the simulation-box size, within the system sizes examined.

\subsection*{E. Equilibrium test of the truncated power-law prediction for \(\mathbf{S}_{\mathbf{0}}\)}

For an equilibrium system of particles interacting through a pair potential \(v(r)\), the treatment of Ref.~\cite{Diamant2025} gives the following expression for the low-wavenumber limit of the static structure factor:
\begin{equation}S_{0} = \left\lbrack 1 + \frac{\rho\widetilde{v}(0)}{T} \right\rbrack^{- 1},\ \widetilde{v}(0) = \int v(r)\,d^{2}r.\end{equation}
For the smoothly truncated inverse-power-law interaction defined in Sec.~A, with \(s = 1\), the smoothing coefficients become \(c_{0} = - \frac{15}{8}r_{c}^{- 1}\), \(c_{2} = \frac{5}{4}r_{c}^{- 3}\), \(c_{4} = - \frac{3}{8}r_{c}^{- 5}\). Using \(v(r) = v_{0}\phi(r)\), the zero-wavenumber Fourier component is
\begin{equation}\widetilde{v}(0) = 2\pi v_{0}\int_{0}^{r_{c}} r\left( r^{- 1} + c_{0} + c_{2}r^{2} + c_{4}r^{4} \right)dr = \frac{5\pi}{8}v_{0}r_{c}.\end{equation}
The corresponding equilibrium prediction is therefore
\begin{equation}S_{0} = \left( 1 + \frac{5\pi\rho v_{0}r_{c}}{8T} \right)^{- 1}.\label{eq:S0pred}\end{equation}
Equation~(\ref{eq:S0pred}) interpolates between two limits set by the length \(\ell_{T} \equiv 8T/(5\pi\rho v_{0})\). For short cutoffs, \(r_{c} \ll \ell_{T}\), \(S_{0} \simeq 1 - r_{c}/\ell_{T}\) approaches the ideal-gas value \(S_{0} = 1\); for long cutoffs, \(r_{c} \gg \ell_{T}\), \(S_{0} \simeq \ell_{T}/r_{c}\) vanishes as \(r_{c}^{-1}\), so that the untruncated repulsion (\(r_{c} \to \infty\)) is hyperuniform. Within this treatment, a longer interaction range therefore monotonically suppresses long-wavelength density fluctuations. To apply this prediction to our model with quenched pair-dependent interaction amplitudes, we use the mean interaction strength \(v_{0} = 25\), together with \(\rho = 0.002\) and the corresponding interaction cutoff \(r_{c}\). No adjustable parameters are introduced. This mean-interaction approximation provides an equilibrium reference for the dependence of long-wavelength density fluctuations on interaction range at sufficiently high temperatures, where interparticle correlations are weak and the mean-field treatment of Ref.~\cite{Diamant2025} becomes exact; it is not an exact result for the disordered model at low temperatures.

\begin{figure}[!t]
\centering
\includegraphics[width=3.37in]{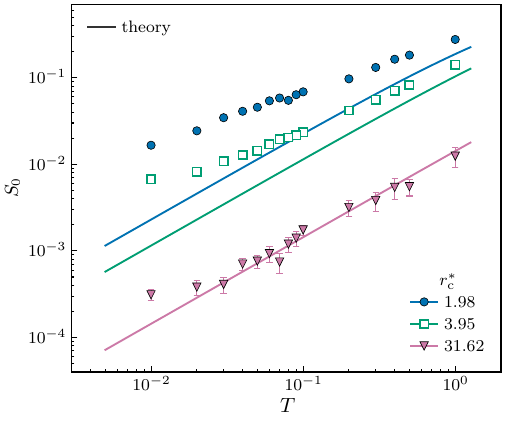}
\caption{\textbf{Equilibrium prediction and cooling-dependent suppression of long-wavelength density fluctuations.} Low-wavenumber limit \(S_{0}\) of the static structure factor, measured from swap-Monte-Carlo configurations sampled along the cooling schedule before the final zero-temperature quench, for \(r_{c}^{*} = 1.98\) (18 samples), 3.95 (18 samples), and 31.62 (72 samples). \(S(k)\) is evaluated using the same wavevectors and radial binning as in Fig.~1a. For \(r_{c}^{*} = 1.98\) and 3.95, \(S_{0}\) is estimated from an inverse-variance-weighted low-\(k\) plateau; for \(r_{c}^{*} = 31.62\), \(S_{0}\) is obtained by extrapolating the low-\(k\) behavior. Error bars account for statistical fitting uncertainty and sensitivity to the fitting window. Solid lines show the parameter-free equilibrium prediction for \(S_{0}\) at the corresponding interaction ranges. The longest-range system approaches the equilibrium prediction at higher temperatures, whereas deviations become apparent upon cooling. Shorter-range systems exhibit larger deviations, particularly at low temperatures.}
\label{figS:S0}
\end{figure}

To test this prediction, we evaluate \(S_{0}\) from finite-temperature configurations saved at the end of each temperature stage during sample preparation, before the final zero-temperature quench (Fig.~\ref{figS:S0}). The static structure factor \(S(k)\) is calculated using the same wavevectors and radial binning as in Fig.~1a of the main text. For \(r_{c}^{*} = 1.98\) and 3.95, \(S(k)\) exhibits a well-defined low-\(k\) plateau over the accessible wave-number range, and \(S_{0}\) is estimated from its inverse-variance-weighted plateau value. For \(r_{c}^{*} = 31.62\), where \(S(k)\) continues to decrease toward the smallest accessible wave numbers, \(S_{0}\) is obtained by extrapolating the low-\(k\) behavior. The reported uncertainties account for both statistical fitting uncertainty and the sensitivity to the fitting window.

The measured \(S_{0}(T)\) decreases systematically with increasing interaction range, consistent with the equilibrium prediction that longer-ranged repulsion more strongly suppresses long-wavelength density fluctuations. The longest-range system (\(r_{c}^{*} = 31.62\)) shows particularly close agreement with the parameter-free prediction over part of the cooling trajectory, whereas deviations become apparent at lower temperatures. Appreciable quantitative deviations are observed at shorter interaction ranges, including temperatures well above the final quench. These discrepancies may reflect limitations of the mean-interaction approximation, incomplete equilibration, or the estimation of \(S_{0}\) from finite wave-number data; their relative contributions are not resolved here. The equilibrium expression therefore captures the systematic interaction-range dependence of low-\(k\) suppression without quantitatively describing every temperature and interaction range.

These results provide an equilibrium-based explanation for the systematic suppression of long-wavelength density fluctuations with increasing interaction range. The same ordering persists after quenching into the inherent structures analyzed in Fig.~1, although the quantitative relationship between the finite-temperature equilibrium prediction and the structure of the resulting glasses remains to be established.

\FloatBarrier
\section*{II. Analysis methods}

This section gives the definitions and computational details of the quantities analyzed in the main text.

\subsection*{A. Quantification of hyperuniformity}

We quantify long-wavelength density fluctuations using the static structure factor \(S(\mathbf{k}) = N^{-1}\left| \sum_{j} \exp\left(- i\mathbf{k} \cdot \mathbf{r}_{j}\right) \right|^{2}\), evaluated at wavevectors commensurate with the periodic box and radially averaged to obtain \(S(k)\).

Because the finite periodic box samples only \(k \geq k_{\min} = 2\pi/L\), we estimate the low-wavenumber limit \(S_{0}\) by an inverse-variance-weighted fit over \(0 < k \leq k_{\mathrm{fit}}\). For the shortest interaction range, where truncation produces a resolved low-\(k\) plateau~\cite{Diamant2025}, we fit \(S(k) = S_{0}\); for longer ranges, we fit \(S(k) = S_{0} + Ak^{\alpha}\). Each fit is repeated for three upper limits \(k_{\mathrm{fit}} = 0.020\), 0.025, and 0.030 (in the units of Fig.~1a of the main text); \(S_{0}\) is taken as the midpoint of the resulting intercepts. Following Ref.~\cite{Torquato2021}, the hyperuniformity index is defined as \(H = S_{0}/S\left( k_{p} \right)\), where \(S\left( k_{p} \right)\) is the principal peak of \(S(k)\). Smaller \(H\) indicates stronger suppression of long-wavelength density fluctuations. Because \(S_{0}\) is extrapolated from finite-system data, \(H\) quantifies the approach to hyperuniformity rather than establishing the strict thermodynamic-limit condition \(S(k \rightarrow 0) = 0\).

\subsection*{B. Normal modes, spatial softness, and soft-spot connectivity}

For each inherent structure, we diagonalize the mass-weighted Hessian \(D\) of the total potential energy~\cite{Mizuno2021}. Since all masses are unity, \(D\) reduces to the bare Hessian. Excluding the two translational modes leaves \(2N - 2\) physical eigenfrequencies \(\omega_{\lambda}\) and orthonormal eigenvectors \(\mathbf{e}_{\lambda} = \left\{ \mathbf{e}_{\lambda,i} \right\}\).

Local low-frequency softness is characterized by the vibrational softness~\cite{Tong2014},
\begin{equation}\psi_{i} = \sum_{\lambda = 1}^{N_{\mathrm{low}}}\frac{\left| \mathbf{e}_{\lambda,i} \right|^{2}}{\omega_{\lambda}^{2}},\label{eq:psi}\end{equation}
which is proportional to the local Debye-Waller factor in the harmonic limit. The sum in Eq.~(\ref{eq:psi}) runs over the lowest 5\% of physical modes (\(N_{\mathrm{low}} \simeq 400\)), and we report \(\psi_{i}/\langle\psi\rangle\). Soft particles are defined as the \(5\%\) with the largest \(\psi_{i}\).

Soft particles separated by less than \(1.6a_{0}\), the first minimum of the pair correlation function, are assigned to the same cluster under periodic boundary conditions. We characterize their organization by the unweighted cluster-size distribution \(P(n)\), defined as the fraction of clusters containing \(n\) particles.

We further quantify the large-cluster tail by \(C_{\mathrm{soft}} \equiv P\left( n > n_{c} \right)\) with a cluster-size threshold \(n_{c} = 10\), which serves as a scalar measure of soft-spot connectivity: smaller \(C_{\mathrm{soft}}\) corresponds to a more fragmented soft landscape. The systematic suppression of \(C_{\mathrm{soft}}\) with interaction range and its relation to \(\gamma_{Y}\) remain unchanged when \(n_{c}\) is varied from 8 to 20 (Sec.~III). We therefore use \(n_{c} = 10\) throughout.

\subsection*{C. Nonaffine response and shear modulus}

For an affine simple shear \(\Delta\gamma\), \(x_{i} \rightarrow x_{i} + \Delta\gamma y_{i}\), the displacement is decomposed as \(\mathbf{u}_{i} = \mathbf{u}_{i}^{\mathrm{A}} + \mathbf{u}_{i}^{\mathrm{NA}}\), with \(\mathbf{u}_{i}^{\mathrm{A}} = \Delta\gamma\, y_{i}\widehat{\mathbf{x}}\), where \(\widehat{\mathbf{x}}\) is the unit vector along \(x\) and \(\mathbf{u}_{i}^{\mathrm{NA}}\) is the relaxation required to restore mechanical equilibrium~\cite{Maloney2006}. We quantify nonaffinity by \(\mu_{\mathrm{NA}} = \sum_{i}\left| \mathbf{u}_{i}^{\mathrm{NA}} \right|^{2}/\sum_{i}\left| \mathbf{u}_{i}^{\mathrm{A}} \right|^{2}\), which vanishes for a purely affine response~\cite{Tong2015}.

The linear response is evaluated directly from the Hessian, \(D\,\mathbf{u}^{\mathrm{NA}}/\Delta\gamma = - \mathbf{\Xi}\) with \(\mathbf{\Xi} = \partial^{2}\Phi/\partial\mathbf{r}\,\partial\gamma\), so that \(\mu_{\mathrm{NA}}\) is independent of \(\Delta\gamma\) by construction. The shear modulus is \(G = G_{\mathrm{A}} - G_{\mathrm{NA}}\), where \(G_{\mathrm{A}}\) is the affine Born contribution~\cite{Born1954} and \(G_{\mathrm{NA}} = V^{- 1}\mathbf{\Xi} \cdot D^{- 1} \cdot \mathbf{\Xi} \geq 0\) is the nonaffine softening~\cite{Maloney2006,Zaccone2011}. We report \(G_{\mathrm{NA}}/G\) as the relative magnitude of nonaffine elastic softening. All quantities are averaged over independently prepared inherent structures.

\subsection*{D. Athermal quasistatic shear and yielding}

Inherent structures are subjected to athermal quasistatic (AQS) simple shear~\cite{Maloney2006,Lemaitre2006}. At each step, an affine strain increment \(\delta\gamma = 10^{- 4}\) is applied to the box and particle coordinates, followed by full energy minimization using the same convergence criterion as in sample preparation. Lees-Edwards boundary conditions are imposed~\cite{Allen2017}, and the shear stress \(\sigma\) is calculated from the virial expression. Each sample is sheared to \(\gamma = 120\%\).

The yield strain \(\gamma_{Y}\) is determined from the ensemble-averaged normalized stress-strain curve \(\sigma(\gamma)/G\). For the shortest interaction range (\(r_{c}^{*} = 1.98\)), whose stress--strain curve rises to a stationary plateau, we first determine the steady-flow stress \(\sigma_{\mathrm{flow}}/G\) by averaging \(\sigma/G\) over the post-yield interval \(\gamma \in [\gamma_{1},\gamma_{2}]\) \(= [0.28, 0.46]\), where the stress has reached its stationary plateau. We then define \(\gamma_{Y}\) as the first strain on the rising branch at which \(\sigma(\gamma_{Y})/G = \sigma_{\mathrm{flow}}/G\).

For the longer interaction ranges (\(r_{c}^{*} \geq 3.95\)), whose stress--strain curves pass through a maximum before softening, \(\gamma_{Y}\) is instead the strain at the global maximum of the ensemble-averaged \(\sigma/G\). In both cases the ensemble-averaged curve is not smoothed.

\subsection*{E. Plastic-event analysis}

Plastic events are identified as stress drops separating smooth elastic-loading branches~\cite{Maloney2006,Nicolas2018}. An event is recorded when \(\Delta(\sigma/G) < -10^{-4}\), using the independently determined linear modulus \(G\); the same threshold is applied at every interaction range. Because a finite strain step can conceal drops smaller than the elastic increase within one step~\cite{Maloney2006}, event counts are resolution-limited lower bounds. We therefore use cumulative dissipation as the primary measure of irreversible activity.

The spatial extent of each event is characterized by the Falk-Langer parameter \(D_{\mathrm{min},i}^{2}\)~\cite{Falk1998}, the residual mean-squared displacement of the neighbors of particle \(i\) across the event after subtracting the best-fit local affine deformation. We define the effective participation number \(N_{\mathrm{eff}} = \left( \sum_{i} D_{\mathrm{min},i}^{2} \right)^{2}/\sum_{i}\left( D_{\mathrm{min},i}^{2} \right)^{2}\), analogous to a vibrational inverse participation ratio~\cite{Mizuno2021}, with larger \(N_{\mathrm{eff}}\) indicating more spatially collective rearrangements.

The cumulative dissipated-energy density is \(\Gamma(\gamma) = \int_{0}^{\gamma}\sigma\left( \gamma' \right)d\gamma' - U_{\mathrm{pot}}(\gamma) + U_{\mathrm{pot}}(0)\)~\cite{Shang2020,Richard2020}, where \(U_{\mathrm{pot}} = \Phi/V\) is the potential energy per unit area and \(V = L^{2}\). Because the elastic-loading branches dissipate no energy, \(\Gamma\) increases only at plastic events. We denote by \(\Delta\Gamma_{e}\) the increase of \(\Gamma\) across the stress drop of event \(e\), that is, its plastic-energy release (written \(\Delta\Gamma\) when the event index is not needed), by \(N_{\mathrm{ev}}\) the number of events recorded up to the maximum imposed strain \(\gamma_{\mathrm{max}} = 120\%\), and by \(\langle\Delta\Gamma\rangle_{\mathrm{event}} = N_{\mathrm{ev}}^{-1}\sum_{e}\Delta\Gamma_{e}\) the mean release per event. At \(\gamma_{\mathrm{max}}\), \(\Gamma \simeq \sum_{e = 1}^{N_{\mathrm{ev}}}\Delta\Gamma_{e} = N_{\mathrm{ev}}\langle\Delta\Gamma\rangle_{\mathrm{event}}\), separating event frequency from mean event strength.

For participation statistics, events are ranked separately for each interaction range by stress-drop magnitude within the pre-yield interval \(\gamma \leq 0.9\gamma_{Y}\), and the largest \(25\%\) are retained. The characteristic participation \(\widetilde{N}_{\mathrm{eff}}\) is the median of \(N_{\mathrm{eff}}\) over the retained events; its 95\% confidence interval is obtained by bootstrap resampling of whole configurations. This system-specific percentile criterion avoids imposing a common absolute threshold on stress-drop distributions that differ by more than an order of magnitude and focuses on mechanically significant events. The suppression of collective participation is robust to this choice: varying the retained fraction from 10\% to 50\%, in four windows of \(\gamma/\gamma_{Y}\) between 0.2 and 1.0, leaves the characteristic participation of short-range events 1.1--2.1 times that of long-range events, and 1.6--2.1 times below \(\gamma/\gamma_{Y} = 0.9\) (Sec.~IV).

\subsection*{F. Topological-defect extraction and spatial correlations}

Topological defects (TDs) in vibrational modes are identified following Ref.~\cite{Wu2023}. For mode \(\lambda\), particle eigenvectors are interpolated onto a square grid as
\begin{equation}\mathbf{u}(\mathbf{r}) = \frac{\sum_{i}\mathbf{e}_{\lambda,i}\,\exp\!\left(- \left| \mathbf{r} - \mathbf{r}_{i} \right|^{2}/\Delta^{2}\right)}{\sum_{i} \exp\!\left(- \left| \mathbf{r} - \mathbf{r}_{i} \right|^{2}/\Delta^{2}\right)},\label{eq:kernel}\end{equation}
using a Gaussian kernel of width \(\Delta = 1.6a_{0}\) in Eq.~(\ref{eq:kernel}) and grid spacing \(0.5a_{0}\). The topological charge of each plaquette is obtained from the winding of \(\theta = \arctan(u_{y}/u_{x})\) around its boundary \(C\), \(q = \frac{1}{2\pi}\oint_{C}\nabla\theta \cdot d\mathbf{l} = 0, \pm 1\). Negative defects (\(q = -1\)) correspond to saddle-like, quadrupolar singularities of the polarization field.

For low-frequency topology, negative defects are accumulated over the ten lowest physical modes, weighted by \(\omega_{\lambda}^{- 2}\) and Gaussian-smoothed under periodic boundary conditions with the same width \(\Delta = 1.6a_{0}\). The resulting density \(\rho_{-}(\mathbf{r})\) is standardized as \(z\left[ \rho_{-} \right] = \left( \rho_{-} - \left\langle \rho_{-} \right\rangle \right)/\sigma_{\rho_{-}}\), where \(\langle\rho_{-}\rangle\) and \(\sigma_{\rho_{-}}\) are its spatial mean and standard deviation. For event-resolved correlations, the plastic core is defined as the top 5\% of particles ranked by \(D_{\min}^{2}\), while defects are extracted from the lowest-frequency non-translational mode immediately preceding the event. The correlations are evaluated in bins of the reduced strain \(\gamma/\gamma_{Y}\) with edges at 0, 0.15, 0.3, 0.5, 0.75, 1.0, 1.25, 1.5, 2.0, 3.0, and 4.0.

\subsection*{G. Topological reorganization across plastic events}

The change in the low-frequency topological landscape across an event is quantified by
\begin{equation}A_{\mathrm{TD}} = \frac{\sum_{q = \pm 1}\int \left| \rho_{q}^{\mathrm{post}}(\mathbf{r}) - \rho_{q}^{\mathrm{pre}}(\mathbf{r}) \right|d^{2}r}{\sum_{q = \pm 1}\int \left[ \rho_{q}^{\mathrm{post}}(\mathbf{r}) + \rho_{q}^{\mathrm{pre}}(\mathbf{r}) \right] d^{2}r}.\label{eq:ATD}\end{equation}

Here \(\rho_{q}\), the density of defects of charge \(q\), is obtained by accumulating defects with equal weights over the lowest 98 physical modes---the lowest 100 computed modes after excluding the two translational modes---and coarse graining them with the same Gaussian kernel. Pre- and post-event fields are constructed independently from the full retained mode sets. Thus, \(A_{\mathrm{TD}}\) [Eq.~(\ref{eq:ATD})] measures aggregate low-frequency defect turnover without requiring mode-by-mode matching, ranging from zero for an unchanged field to unity for complete turnover. Associations between event properties are quantified by the Spearman rank correlation coefficient \(r_{s}\). Events with \(\Delta\Gamma/G < 10^{-7}\), which lie below the minimum of the bimodal distribution of \(\Delta\Gamma/G\), are referred to as weak near-threshold events.

For representative events, the pre-event panel overlays the \(D_{\mathrm{min}}^{2}\) field with the immediately preceding lowest-frequency non-translational mode. After the selected stress drop, we identify the physical mode with the largest absolute overlap with this pre-event mode and overlay it with the \(D_{\mathrm{min}}^{2}\) field of the next catalogued event. This construction probes whether a rearrangement exhausts the susceptible structure or leaves an organized mode associated with a subsequent event.

In Fig.~4 of the main text, the eigenvector fields are Gaussian coarse grained for clarity. Sec.~V.A shows the same event-resolved analysis for the short-range system, and Sec.~V.B shows analogous maps obtained by superposing the ten lowest modes for the long- and short-range systems.

\subsection*{H. Spatial correlations between topological defects and plastic-event cores}

To quantify the spatial association between topological defects (TDs) and plastic rearrangements, we calculate the charge-resolved spatial correlation \(g_{\mathrm{TD}}^{\pm}(r)\) between plastic-event cores and positive (\(+\)) or negative (\(-\)) TDs. Here, the core of each plastic event is identified from the corresponding particle-resolved \(D_{\mathrm{min}}^{2}\) field as the top 5\% of particles with the largest values, and \(r\) denotes the distance from the event core.

We characterize the near-core association by the integrated correlation
\begin{equation}C_{\mathrm{TD}}^{\pm}\left( r_{0} \right) = \int_{0}^{r_{0}/a_{0}}\left[ g_{\mathrm{TD}}^{\pm}(x) - 1 \right] dx,\label{eq:CTD}\end{equation}%
where \(x = r/a_{0}\), \(r_{0}\) is the integration cutoff, and \(a_{0}\) denotes the mean interparticle spacing. Unless otherwise stated, we use \(r_{0} = 10a_{0}\) in Eq.~(\ref{eq:CTD}). \(C_{\mathrm{TD}}^{-}\) and \(C_{\mathrm{TD}}^{+}\) therefore quantify the spatial association of negative and positive TDs, respectively, with plastic-event cores over the local range \(r \leq r_{0}\). The qualitative strain dependence is insensitive to the precise choice of \(r_{0}\) over the range examined (Sec.~V.D).

For the strain-resolved analysis in Fig.~4f of the main text, plastic events are grouped according to their reduced strain \(\gamma/\gamma_{Y}\), and \(C_{\mathrm{TD}}^{\pm}\) is evaluated separately for each strain bin and interaction range. Uncertainties are estimated using configuration-level bootstrap resampling, with error bars representing 95\% confidence intervals. Only bins containing at least 30 events from at least nine configurations are shown.

\FloatBarrier
\section*{III. Yield strain versus long-wavelength structure and soft connectivity}

\begin{figure}[!t]
\centering
\makebox[\linewidth][c]{\includegraphics[width=6.69in]{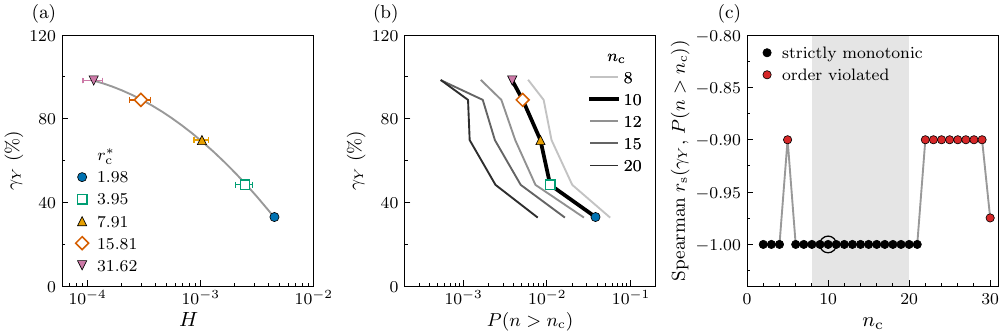}}%
\caption{\textbf{Correlation of yield strain with long-wavelength density fluctuation and soft-region connectivity.} \panel{a} Yield strain \(\gamma_{Y}\) versus the hyperuniformity index \(H\) for the five interaction ranges studied in the main text (data from Fig.~1c). Error bars indicate standard errors of \(H\) across independently prepared samples; the gray line is a guide to the eye. \panel{b} Robustness of the relationship between yield strain and soft-region connectivity to the cluster-size threshold \(n_{c}\). Yield strain \(\gamma_{Y}\) is plotted against \(P(n > n_{c})\) for \(n_{c}\) = 8, 10, 12, 15, and 20. The thicker curve corresponds to \(n_{c}\) = 10, used in the main text; symbols identify the five interaction ranges. \panel{c} Spearman rank correlation between \(\gamma_{Y}\) and \(P(n > n_{c})\) as a function of \(n_{c}\). Black symbols indicate thresholds for which the five interaction ranges retain a strictly monotonic ordering of \(P(n > n_{c})\); red symbols indicate the thresholds at which this ordering is violated. The shaded region highlights the threshold range \(8 \leq n_{c} \leq 20\) considered in the robustness analysis, and the open circle marks the main-text choice \(n_{c} = 10\). Cluster-size distributions are pooled over configurations.}
\label{figS:yieldstructure}
\end{figure}

Figure~\ref{figS:yieldstructure}a shows the yield strain \(\gamma_{Y}\) of Fig.~1c directly against the hyperuniformity index \(H\). The yield strain decreases monotonically with increasing \(H\): as \(H\) decreases by a factor of about 40 from the shortest- to the longest-range system, \(\gamma_{Y}\) increases from 33\% to 98\%. With only five interaction ranges, we do not attempt to infer a functional form. Figures~\ref{figS:yieldstructure}b and \ref{figS:yieldstructure}c show that the relation between \(\gamma_{Y}\) and the soft-connectivity measure \(P(n > n_{c})\), where \(n_{c}\) is the cluster-size threshold defined in Sec.~II.B, is unchanged for \(8 \leq n_{c} \leq 20\).

\FloatBarrier
\section*{IV. Robustness of the participation statistics}

\begin{figure}[!t]
\centering
\makebox[\linewidth][c]{\includegraphics[width=6.69in]{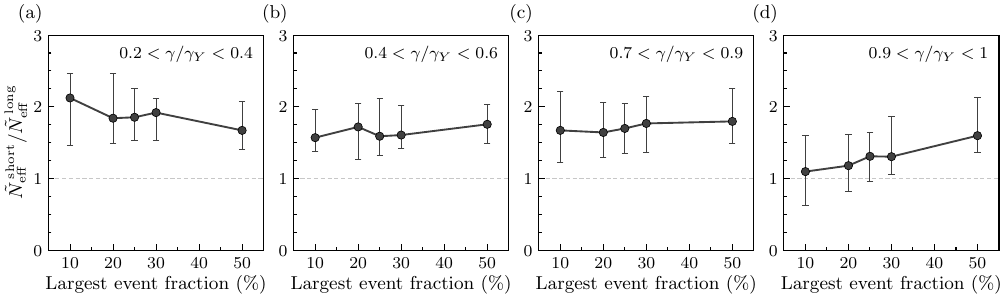}}%
\caption{\textbf{Robustness of reduced collective participation to the event-selection threshold.} Ratio of the median effective participation number, \(\widetilde{N}_{\mathrm{eff}}^{\mathrm{short}}/\widetilde{N}_{\mathrm{eff}}^{\mathrm{long}}\), between the shortest-range (\(r_{c}^{*} = 1.98\)) and the longest-range (\(r_{c}^{*} = 31.62\)) system, evaluated for the largest 10\%, 20\%, 25\%, 30\%, and 50\% of stress-drop events within four reduced-strain windows: \panel{a} \(0.2 < \gamma/\gamma_{Y} < 0.4\), \panel{b} \(0.4 < \gamma/\gamma_{Y} < 0.6\), \panel{c} \(0.7 < \gamma/\gamma_{Y} < 0.9\), \panel{d} \(0.9 < \gamma/\gamma_{Y} < 1.0\). Event-selection thresholds are determined separately for each system and strain window. Error bars indicate 95\% confidence intervals obtained from 2000 whole-configuration bootstrap resamples; the dashed horizontal line marks a ratio of unity. Across the first three strain windows, the ratio remains between 1.57 and 2.12, with all confidence intervals above unity, demonstrating that reduced participation at longer interaction range is robust to the retained event fraction. In the final window immediately preceding yielding, the difference becomes less pronounced, and the confidence intervals include unity for the 10\%, 20\%, and 25\% selections.}
\label{figS:fraction}
\end{figure}

The main-text analysis of collective participation (Fig.~3e,f) focuses on the largest 25\% of pre-yield stress-drop events. Figure~\ref{figS:fraction} demonstrates that the reduction in participation at longer interaction range is robust to the event-selection threshold. The ratio of the median effective participation number \(\widetilde{N}_{\mathrm{eff}}\) in the shortest-range system to that in the longest-range system remains above unity when the retained fraction is varied from 10\% to 50\%. Across the three analyzed strain windows below \(\gamma/\gamma_{Y} = 0.9\), this ratio ranges from approximately 1.6 to 2.1, with all 95\% bootstrap confidence intervals above unity. Immediately before yielding (\(0.9 < \gamma/\gamma_{Y} < 1\)), the difference becomes less pronounced, and the confidence intervals include unity for the largest 10\%, 20\%, and 25\% selections.

\begin{figure}[!t]
\centering
\makebox[\linewidth][c]{\includegraphics[width=6.40in]{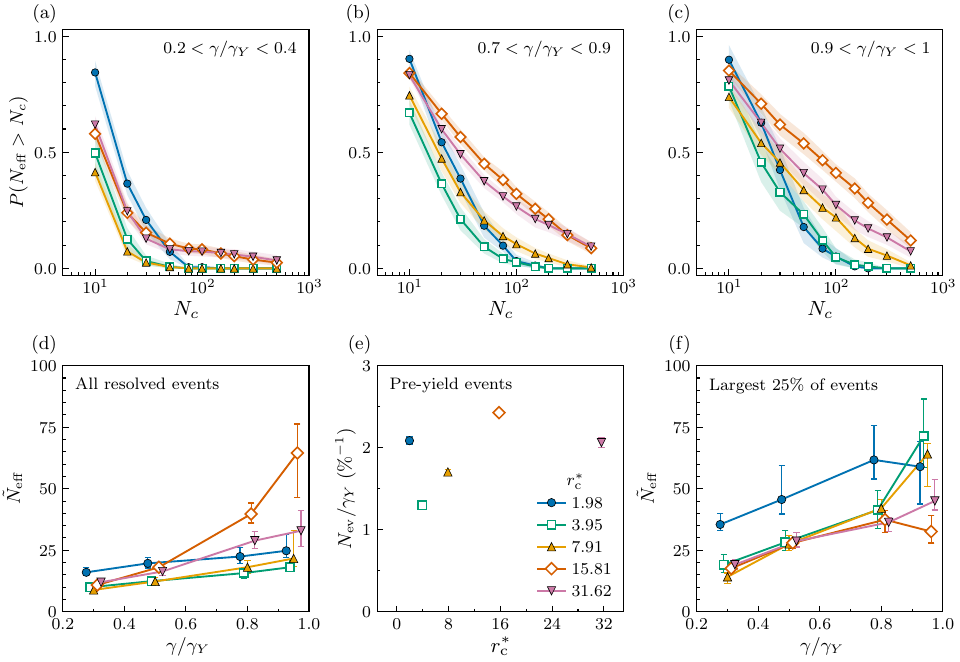}}%
\caption{\textbf{Plastic-event participation and occurrence across interaction ranges.} \panel{a}--\panel{c} Complementary cumulative distributions \(P(N_{\mathrm{eff}} > N_{c})\), i.e., the fraction of events whose effective participation number exceeds the threshold \(N_{c}\) (horizontal axis), for all resolved events in three reduced-strain windows: \panel{a} \(0.2 < \gamma/\gamma_{Y} < 0.4\), \panel{b} \(0.7 < \gamma/\gamma_{Y} < 0.9\), and \panel{c} \(0.9 < \gamma/\gamma_{Y} < 1.0\). Shaded bands indicate bootstrap confidence intervals. \panel{d} Median effective participation number \(\widetilde{N}_{\mathrm{eff}}\) versus reduced strain \(\gamma/\gamma_{Y}\) for all resolved plastic events. \panel{e} Pre-yield event density, defined as the mean number of resolved events per configuration per 1\% applied strain, as a function of the reduced interaction range \(r_{c}^{*}\). Error bars denote standard errors across independent configurations. \panel{f} As (d), for the largest 25\% of stress-drop events within each strain window. Results in (d) and (f) are shown for all five interaction ranges, with error bars indicating 95\% bootstrap confidence intervals. Major stress-drop events generally exhibit lower median participation in the longest-range system than in the shortest-range system, with the difference becoming less pronounced near yielding. By contrast, the participation statistics of all resolved events show no systematic monotonic suppression with increasing interaction range, and longer-range systems can retain pronounced high-participation tails. Thus, the reduced collective participation reported in Fig.~3 is most clearly observed among mechanically significant stress-drop events rather than reflecting a uniform suppression of spatially extended plastic rearrangements.}
\label{figS:allevents}
\end{figure}

This trend does not extend uniformly to all plastic events. When all resolved events are included, longer-range systems can retain pronounced high-participation tails (Fig.~\ref{figS:allevents}a--c), and the median participation shows no monotonic ordering with interaction range (Fig.~\ref{figS:allevents}d). The density of resolved pre-yield events also varies nonmonotonically with interaction range (Fig.~\ref{figS:allevents}e). By contrast, for the largest 25\% of stress-drop events, median participation generally increases as yielding is approached, while remaining lower in the longest-range system than in the shortest-range system across the analyzed strain windows (Fig.~\ref{figS:allevents}f). Together, these results demonstrate that increasing interaction range does not uniformly suppress plastic activity or spatially extended rearrangements. Rather, its most systematic effect is to reduce the collective participation of mechanically significant stress-drop events, particularly away from the immediate vicinity of yielding.

\FloatBarrier
\section*{V. Topological reorganization and low-frequency mode structure}

To further characterize the topological organization of the low-frequency mechanical landscape discussed in Fig.~4 of the main text, we provide complementary real-space visualizations and robustness analyses. Figure~\ref{figS:shortTD} examines representative plastic events in the shortest-range system, allowing comparison with the longest-range system shown in Fig.~4. Figure~\ref{figS:multimode} tests the sensitivity of the observed spatial organization to the choice of eigenmode by superposing the ten lowest-frequency physical modes. Figure~\ref{figS:ATDall} extends the event-resolved analysis of topological activity to all five interaction ranges and examines the distinction between spatial participation and mechanical significance in the longest-range system. Together, these analyses provide complementary evidence for the spatial and statistical features of low-frequency topological reorganization associated with plastic deformation.

\subsection*{A. Real-space topological organization in the shortest-range system}

\begin{figure}[!t]
\centering
\makebox[\linewidth][c]{\includegraphics[width=6.69in]{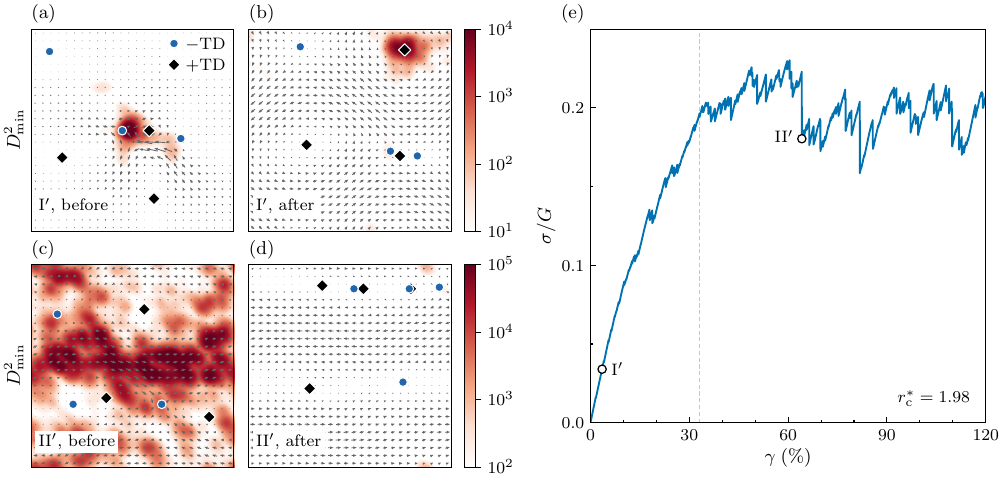}}%
\caption{\textbf{Topological reorganization during localized and post-yield plastic events in the shortest-range system.} \panel{a}--\panel{d} Low-frequency mode polarization fields and topological defects before and after two representative plastic events in the shortest-range system (\(r_{c}^{*} = 1.98\)), using the same representation as in Fig.~4a--d. \panel{a} and \panel{b} A localized early pre-yield event (I\(^{\prime}\)) at \(\gamma \simeq 3.5\%\). \panel{c} and \panel{d} A large event (II\(^{\prime}\)) immediately following the stress maximum at \(\gamma \simeq 64.2\%\). Arrows show the Gaussian-coarse-grained polarization field of the lowest physical mode, with a common arrow scale across all four panels. Blue circles and black diamonds mark negative and positive topological defects, respectively. Background colors represent \(D_{\min}^{2}\) on logarithmic scales spanning three decades for each event, with separate color scales for I\(^{\prime}\) and II\(^{\prime}\). As in Fig.~4, the post-event background corresponds to the \(D_{\min}^{2}\) field of the next catalogued event. \panel{e} Normalized stress--strain curve \(\sigma/G\) for the same configuration, with events I\(^{\prime}\) and II\(^{\prime}\) marked. The vertical dashed line indicates the yield strain \(\gamma_{Y}\).}
\label{figS:shortTD}
\end{figure}

Figure~\ref{figS:shortTD} provides a complementary real-space view of representative plastic events in the shortest-range system \(\left( r_{c}^{*} = 1.98 \right)\), using the same visualization scheme as in Fig.~4a--d. During early loading, a localized pre-yield rearrangement occurs near a negative topological defect within a spatially confined low-frequency polarization field (Fig.~\ref{figS:shortTD}a,b). By contrast, a large event immediately following the stress maximum is associated with a more spatially extended low-frequency structure containing multiple topological defects (Fig.~\ref{figS:shortTD}c,d). The positions of these events along the corresponding stress--strain trajectory are indicated in Fig.~\ref{figS:shortTD}e.

This contrast resembles that observed between the representative early and near-yield events in the longest-range system (Fig.~4a--d). In both systems, early localized rearrangements are associated with relatively confined defect environments, whereas large events near or immediately after yielding involve more extended, multi-defect structures. These representative configurations complement the strain-dependent defect--core correlations in Fig.~4f, which show that the preferential association of negative defects with plastic-event cores weakens under deformation. The real-space comparisons therefore suggest that the qualitative distinction between localized and extended low-frequency organizations is not unique to the longest-range system.

\subsection*{B. Robustness to superposition of low-frequency modes}

The topological analysis in Fig.~4 identifies defects from the lowest physical mode before each plastic event and its best-overlap partner after the event. To examine whether the observed spatial organization depends on this single-mode representation, we construct a multimode negative-defect density by combining the negative topological defects of the ten lowest-frequency physical modes. Each mode is weighted by the inverse of its corresponding Hessian eigenvalue, consistent with the low-frequency weighting used in the vibrational-softness analysis. The resulting field is Gaussian-smoothed with periodic boundary conditions and standardized by subtracting its spatial mean and dividing by its spatial standard deviation, \(z = (\rho_{-} - \left\langle \rho_{-} \right\rangle)/\sigma_{\rho_{-}}\).

\begin{figure}[!t]
\centering
\makebox[\linewidth][c]{\includegraphics[width=6.69in]{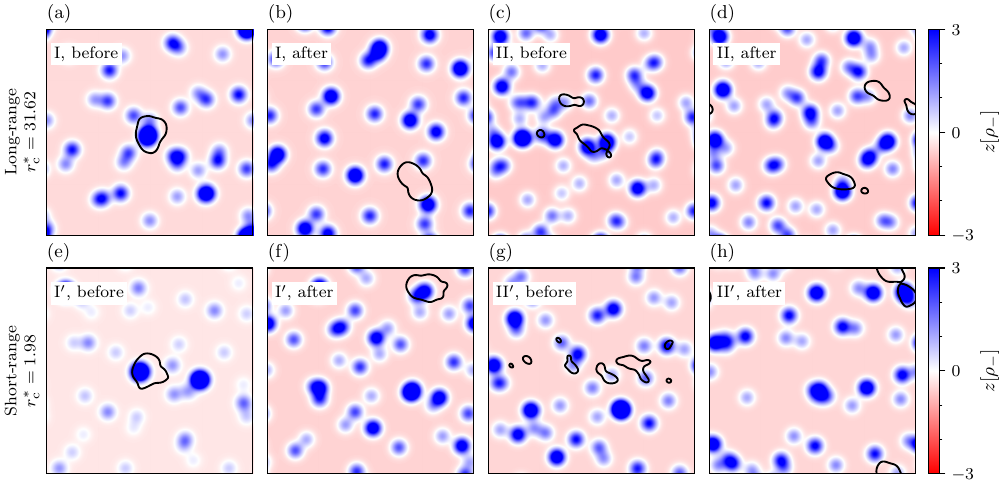}}%
\caption{\textbf{Multimode topological organization associated with localized and large plastic events.} \panel{a}--\panel{d} Weighted superposition of negative-topological-defect densities from the ten lowest-frequency physical modes for the same configurations and events I and II shown in Fig.~4a--d of the main text (\(r_{c}^{*} = 31.62\)). \panel{e}--\panel{h} Corresponding results for events I\(^{\prime}\) and II\(^{\prime}\) in the shortest-range system (\(r_{c}^{*} = 1.98\)), shown in Fig.~\ref{figS:shortTD}: a localized early pre-yield event at \(\gamma \simeq 3.5\%\) (e,f) and a large event immediately following the stress maximum at \(\gamma \simeq 64.2\%\) (g,h). Individual mode contributions are weighted by \(1/\lambda\), where \(\lambda\) is the corresponding Hessian eigenvalue. The resulting defect-density field is Gaussian-smoothed under periodic boundary conditions and standardized as \(z[\rho_{-}]\), with the smoothing length defined in Sec.~II.F. Blue regions indicate enhanced negative-defect density relative to the spatial mean, whereas red regions indicate depleted density. Black contours enclose the upper 2\% of the smoothed \(D_{\min}^{2}\) field associated with the corresponding plastic event; post-event contours refer to the next catalogued event. The multimode representation preserves the qualitative contrast between localized early events and more spatially extended defect organizations associated with large events.}
\label{figS:multimode}
\end{figure}

For the longest-range system \(\left( r_{c}^{*} = 31.62 \right)\), the multimode representation retains the qualitative spatial contrast observed in Fig.~4 (Fig.~\ref{figS:multimode}a--d). For the early pre-yield localized event, enhanced negative-defect density is concentrated in relatively confined regions near the rearrangement (Fig.~\ref{figS:multimode}a,b). For the large event near yielding, multiple defect-rich regions appear within the extended low-frequency landscape (Fig.~\ref{figS:multimode}c,d), and the regions of strongest nonaffine displacement \(D_{\min}^{2}\) show spatial associations with some of these defect-rich regions, although the correspondence is not one-to-one.

A similar contrast is observed in the shortest-range system (\(r_{c}^{*} = 1.98\); Fig.~\ref{figS:multimode}e--h). The early pre-yield event is associated with a relatively localized negative-defect-density enhancement (Fig.~\ref{figS:multimode}e,f), whereas the large event immediately following the stress maximum involves a more distributed organization of defect-rich regions (Fig.~\ref{figS:multimode}g,h). Thus, the representative localized-to-extended contrast persists when the ten lowest-frequency modes are combined and is observed at both limiting interaction ranges. These results indicate that the qualitative spatial organization highlighted in Fig.~4 is not restricted to the lowest individual mode or to the longest-range system.

\subsection*{C. Energy release, spatial participation, and topological activity}

\begin{figure}[!t]
\centering
\makebox[\linewidth][c]{\includegraphics[width=6.69in]{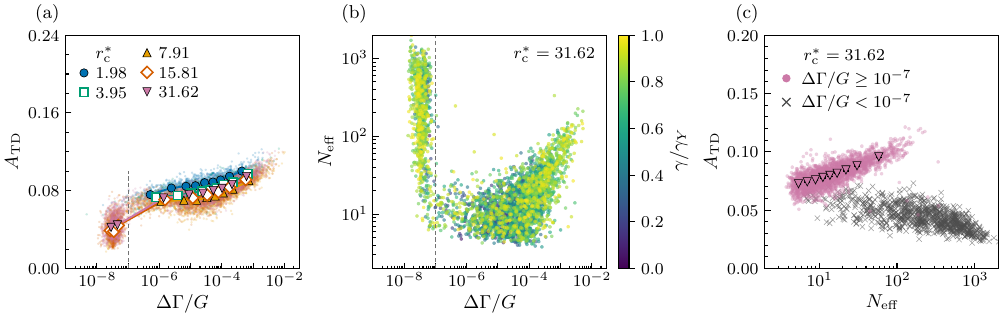}}%
\caption{\textbf{Energy release, spatial participation, and topological activity of individual pre-yield plastic events.} \panel{a} Normalized topological activity \(A_{\mathrm{TD}}\) versus plastic-energy release \(\Delta\Gamma/G\) for all resolved pre-yield events across the five interaction ranges (\(r_{c}^{*} = 1.98\), 3.95, 7.91, 15.81, and 31.62). Faint points represent individual events; connected symbols indicate medians within nine equal-count energy bins, with 95\% confidence intervals obtained by bootstrapping whole configurations. The Spearman rank correlations between \(A_{\mathrm{TD}}\) and \(\Delta\Gamma/G\) are \(r_{s} = 0.76\), 0.74, 0.78, 0.89, and 0.87, respectively, demonstrating a systematic positive association across interaction ranges. \panel{b} Effective participation number \(N_{\mathrm{eff}}\) versus \(\Delta\Gamma/G\) for the longest-range system (\(r_{c}^{*} = 31.62\)), with points colored by the reduced event strain \(\gamma/\gamma_{Y}\). Weak, near-threshold events (\(\Delta\Gamma/G < 10^{-7}\)) can exhibit unusually large spatial participation despite negligible energy release, whereas more energetic events generally involve appreciable participation and occur closer to yielding. \panel{c} \(A_{\mathrm{TD}}\) versus \(N_{\mathrm{eff}}\) for the longest-range system, separating events with \(\Delta\Gamma/G \geq 10^{-7}\) (pink circles) from weaker events with \(\Delta\Gamma/G < 10^{-7}\) (gray crosses). Triangles indicate binned medians for the higher-energy population, with 95\% bootstrap confidence intervals. The corresponding Spearman correlations are \(r_{s} = 0.73\) and \(-0.67\), respectively. Vertical dashed lines in (a,b) mark \(\Delta\Gamma/G = 10^{-7}\), separating the two event populations identified from the energy-release distribution.}
\label{figS:ATDall}
\end{figure}

To examine the relationship between plastic-energy release and topological reorganization across interaction ranges, we extend the event-resolved analysis of Fig.~4e to all five systems (Fig.~\ref{figS:ATDall}a). The normalized topological activity \(A_{\mathrm{TD}}\) increases systematically with the released plastic energy \(\Delta\Gamma/G\) at every interaction range, with Spearman rank correlation coefficients of 0.76, 0.74, 0.78, 0.89, and 0.87 for \(r_{c}^{*} = 1.98\), 3.95, 7.91, 15.81, and 31.62, respectively. Medians calculated over nine equal-count energy bins exhibit the same increasing trend, with bootstrap confidence intervals substantially smaller than the observed variation. These results demonstrate that the positive association between energy release and topological reorganization is not restricted to the longest-range system examined in the main text.

The relationship between spatial participation and topological activity is more complex. In the longest-range system, the distribution of \(\Delta\Gamma/G\) separates a population of weak, near-threshold events (\(\Delta\Gamma/G < 10^{-7}\)) from events with appreciable energy release (Fig.~\ref{figS:ATDall}b). Despite their negligible energy release, these weak events can exhibit unusually large effective participation numbers, with a median \(N_{\mathrm{eff}} \approx 230\). Their spatially extended nonaffine displacements are therefore not accompanied by comparably strong topological reorganization. By contrast, more energetic events generally involve substantial participation and tend to occur closer to yielding.

This distinction is reflected in the relationship between \(A_{\mathrm{TD}}\) and \(N_{\mathrm{eff}}\) (Fig.~\ref{figS:ATDall}c). For events with \(\Delta\Gamma/G \geq 10^{-7}\), topological activity increases with participation, with a Spearman correlation coefficient of \(r_{s} = 0.73\). For weak events below this threshold, the correlation is instead negative (\(r_{s} = -0.67\)), and topological activity remains comparatively small despite their large participation numbers. Thus, spatially extended nonaffine motion does not necessarily imply substantial rearrangement of the low-frequency defect landscape. Rather, pronounced topological reorganization is more consistently associated with events that release appreciable plastic energy.

Together, these results complement the participation statistics in Figs.~\ref{figS:fraction} and \ref{figS:allevents} by distinguishing spatial extent from mechanical significance. The persistence of weak but spatially extended events at longer interaction range is compatible with the reduced collective participation of major stress-drop events reported in Fig.~3. Topological activity provides an additional measure of event-induced changes in the low-frequency mechanical landscape, revealing that extensive particle motion and substantial mechanical reorganization need not coincide.

\FloatBarrier
\subsection*{D. Robustness of defect--core correlations to the integration cutoff}

\begin{figure}[!t]
\centering
\makebox[\linewidth][c]{\includegraphics[width=6.69in]{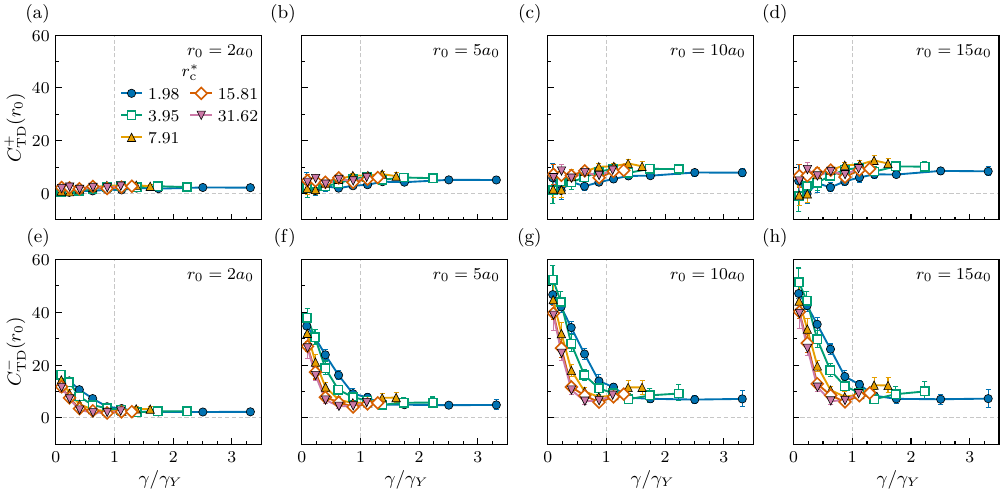}}%
\caption{\textbf{Robustness of defect--core correlations to the integration cutoff.} Integrated correlations \(C_{\mathrm{TD}}^{+}(r_{0})\) \panel{a}--\panel{d} and \(C_{\mathrm{TD}}^{-}(r_{0})\) \panel{e}--\panel{h} between topological defects and plastic-event cores, evaluated for integration cutoffs \(r_{0} = 2a_{0}\), \(5a_{0}\), \(10a_{0}\), and \(15a_{0}\) (left to right) across all five interaction ranges. Data are grouped into the same reduced-strain bins as in Fig.~4f; dashed vertical lines mark \(\gamma/\gamma_{Y} = 1\). For negative defects, the early-loading correlations exceed those near yielding and during plastic flow for every interaction range and integration cutoff, with the lower bounds of the corresponding 95\% confidence intervals for the difference remaining positive. The additional decrease from the near-yield regime to plastic flow is statistically resolved only for \(r_{c}^{*} = 1.98\) and 3.95. Positive-defect correlations show no comparable systematic decrease. Although the absolute correlation amplitudes depend on \(r_{0}\), the qualitative weakening of negative-defect enrichment under deformation is robust across the tested integration cutoffs.}
\label{figS:CTDr0}
\end{figure}

To assess the sensitivity of the defect--core correlations to the integration cutoff, we calculate \(C_{\mathrm{TD}}^{+}\) and \(C_{\mathrm{TD}}^{-}\) for \(r_{0} = 2a_{0}\), \(5a_{0}\), \(10a_{0}\), and \(15a_{0}\) across all five interaction ranges (Fig.~\ref{figS:CTDr0}). Although the correlation amplitudes depend on \(r_{0}\), the preferential association of negative defects with plastic-event cores consistently weakens with increasing strain. For every interaction range and cutoff, negative-defect correlations are significantly stronger during early loading than near yielding or in the plastic-flow regime, whereas positive-defect correlations show no comparable systematic decrease. A further statistically resolved decrease between the near-yield and flow regimes occurs only for the two shortest interaction ranges. These results demonstrate that the strain-dependent weakening of negative-defect enrichment reported in Fig.~4 is not an artifact of the particular integration cutoff used in the main-text analysis.

\FloatBarrier
\section*{VI. Dependence on the interaction exponent}

\begin{figure}[!t]
\centering
\makebox[\linewidth][c]{\includegraphics[width=6.69in]{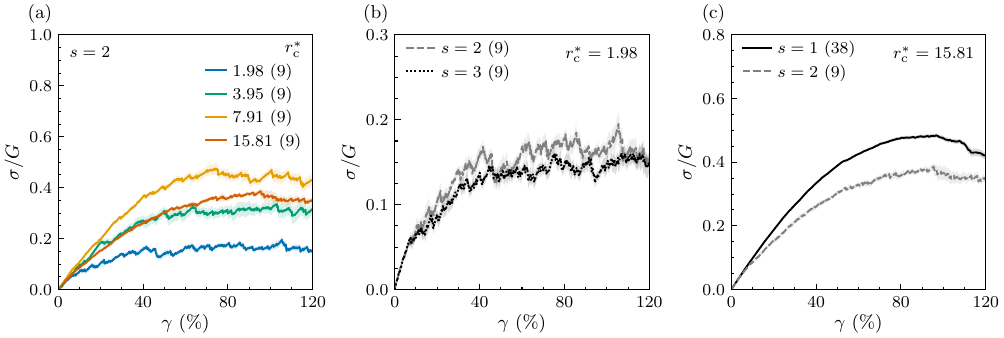}}%
\caption{\textbf{Dependence of the stress--strain response on the inverse-power-law exponent.} Ensemble-averaged normalized stress-strain curves, \(\sigma/G\), obtained under athermal quasistatic shear for systems with different interaction exponents \(s\) and reduced interaction range \(r_{c}^{*}\). The shear modulus \(G\) is determined from the initial slope of each ensemble-averaged stress-strain curve over the first 0.5\% strain. Shaded bands indicate standard errors of the mean, and the sample numbers are given in parentheses. \panel{a} For \(s = 2\), the mechanical response is compared across \(r_{c}^{*} = 1.98\), 3.95, 7.91, and 15.81. The peak and post-peak stress responses vary nonmonotonically with interaction range, with the \(r_{c}^{*} = 15.81\) curve lying below that for \(r_{c}^{*} = 7.91\). \panel{b} For \(r_{c}^{*} = 1.98\), the \(s = 2\) and \(s = 3\) systems exhibit similar normalized stress-strain responses. \panel{c} For \(r_{c}^{*} = 15.81\), the longer-ranged \(s = 1\) interaction produces a higher peak normalized stress than \(s = 2\). These comparisons are qualitative because only nine independent samples are available for the \(s = 2\) and \(s = 3\) systems, compared with 38 samples for \(s = 1\) in (c).}
\label{figS:exponent}
\end{figure}

All results presented in the main text are obtained for the inverse-power-law exponent \(s = 1\). To assess the sensitivity of the mechanical response to the interaction exponent, we performed additional athermal quasistatic shear simulations of smaller systems (\(N = 1000\)) with \(s = 2\) and \(s = 3\) (Fig.~\ref{figS:exponent}). For \(s = 2\), increasing the interaction cutoff modifies both the peak and post-peak normalized stress, but the response is not strictly monotonic with interaction range (Fig.~\ref{figS:exponent}a). At the shortest cutoff (\(r_{c}^{*} = 1.98\)), the \(s = 2\) and \(s = 3\) systems exhibit similar normalized stress-strain curves (Fig.~\ref{figS:exponent}b). At \(r_{c}^{*} = 15.81\), the \(s = 1\) system reaches a higher peak normalized stress than the \(s = 2\) system (Fig.~\ref{figS:exponent}c).

These comparisons indicate that the mechanical response depends on both the interaction cutoff and the radial decay of the repulsion. Because the additional \(s = 2\) and \(s = 3\) simulations are based on only nine independent samples per condition, we regard these results as qualitative. We therefore do not extract yield strains \(\gamma_{Y}\) or hyperuniformity indices \(H\) for these exponents, nor do we test whether the \(\gamma_{Y}\)--\(H\) relationship established for \(s = 1\) (Fig.~\ref{figS:yieldstructure}a) extends to other interaction exponents. The generality of the structural--mechanical relationship identified in the main text thus remains to be established.

\FloatBarrier
\bibliography{refs}